\documentclass[a4paper,onecolumn,unpublished,11pt]{quantumarticle}
\pdfoutput=1
\usepackage[utf8]{inputenc}
\usepackage[english]{babel}
\usepackage[T1]{fontenc}
\usepackage{amssymb,amsfonts,amsthm}
\usepackage{mathcomp}
\usepackage{mathtools}
\usepackage{braket}
\usepackage{graphicx}
\usepackage{tikz}
\usetikzlibrary{calc, angles, quotes, decorations.pathreplacing}
\usetikzlibrary{arrows.meta}
\usepackage{ascmac} 
\usepackage{pgfplots}
\usepgfplotslibrary{fillbetween}
\usepackage{enumitem}
\usepackage{subcaption}
\usepackage{float}
\usepackage[normalem]{ulem}
\usepackage{placeins}
\pgfplotsset{compat=1.18}
\pgfplotsset{
	colormap={myjet}{
		rgb255=(0,0,128)
		rgb255=(0,0,255)
		rgb255=(0,255,255)
		rgb255=(128,255,128)
		rgb255=(255,255,0)
		rgb255=(255,128,0)
		rgb255=(255,0,0)
		rgb255=(128,0,0)
	}
}
\usepackage{bm}
\usepackage[numbers,sort&compress]{natbib}
\usepackage{hyperref}
\graphicspath{{fig_i/}}
\newcommand{\cS}{\mathcal{S}}
\newcommand{\cSl}{\cS^{\mathrm{line}}_0}
\newcommand{\tr}{\operatorname{Tr}}
\newcommand{\conv}{\operatorname{conv}}
\newcommand{\aff}{\operatorname{aff}}

\newcommand{\Axx}{A^{\vec{x}}}
\newcommand{\Azz}{A^{\vec{z}}}
\newcommand{\Axxb}{\mathbf{A}^{\vec{x}}}
\newcommand{\Azzb}{\mathbf{A}^{\vec{z}}}
\newcommand{\Ax}{A^{t\vec{x}}}
\newcommand{\Az}{A^{t\vec{z}}}
\newcommand{\vp}{\varphi}
\newcommand{\Axt}{ A^{t\vec{m}_{\theta}} }
\newcommand{\Azt}{ A^{t\vec{n}_{\theta}} }
\newcommand{\Axtb}{ \mathbf{A}^{t\vec{m}_{\theta}} }
\newcommand{\Aztb}{ \mathbf{A}^{t\vec{n}_{\theta}} }
\newcommand{\Axxt}{ A^{\vec{m}_{\theta}} }
\newcommand{\Azzt}{ A^{\vec{n}_{\theta}} }
\newcommand{\Axxtb}{ \mathbf{A}^{\vec{m}_{\theta}} }
\newcommand{\Azztb}{ \mathbf{A}^{\vec{n}_{\theta}} }

\newcommand{\mc}[1]{\mathcal{#1}}

\newcommand{\R}{\mathbb R}

\newcommand{\C}{\mathbb C}

\theoremstyle{plain}
\newtheorem{thm}{Theorem}
\newtheorem{lem}{Lemma}
\newtheorem{dfn}{Definition}

\newtheorem{cor}{Corollary}

\begin{document}
	%--------------------------------------------------
	\title{Quantifying a Hierarchy of Measurement Incompatibility under State Restrictions}
	%--------------------------------------------------
	\author{Takehiro Sudo}
	\affiliation{Graduate School of Engineering and Science, Shibaura Institute of Technology, Saitama, Saitama 337-0003, Japan}
	\email{sudo.takehiro03@gmail.com}
	\orcid{0009-0004-2955-8750}
	
	\author{Ryo Takakura}
	\affiliation{Center for Quantum Information and Quantum Biology, The University of Osaka, Toyonaka, Osaka 560-0043, Japan}
	\affiliation{Department of Physics, Graduate School of Science, The University of Osaka, Toyonaka, Osaka 560-0043, Japan}
	\email{takakura.ryo.qiqb@osaka-u.ac.jp}
	\orcid{0000-0001-5469-1503}
	
	\author{Kiyotaka Yoshimura}
	\affiliation{Graduate School of Engineering and Science, Shibaura Institute of Technology, Saitama, Saitama 337-0003, Japan}
	
	\author{Kaito Nakatsuka}
	\affiliation{Graduate School of Human Sciences, The University of Osaka, Suita, Osaka 565-0871, Japan}
	\orcid{0009-0009-6035-3768}
	
	\author{Gen Kimura}
	\affiliation{Graduate School of Information Sciences, Tohoku University, Sendai, Miyagi 980-8579, Japan}
	\email{gen.kimura.quant@gmail.com}
	\orcid{0000-0003-4288-2024}
	
	\maketitle
	%--------------------------------------------------
	\begin{abstract}
		Measurement incompatibility is usually quantified without restricting the quantum states available to detect it.
		In this study, we introduce the robustness of incompatibility under state restrictions (RoI-SR), which quantifies the noise tolerance of incompatibility detectable using a fixed number of states and provides a quantitative hierarchy based on the number of available states.
		For qubit systems, we establish a necessary and sufficient condition for arbitrary pairs of unbiased binary measurements to be compatible on every line segment of the Bloch ball.
		This result completely characterizes when incompatibility can be detected using only two states.
		Using this characterization, we analytically determine the two-state RoI-SR for pairs of rank-one qubit PVMs under depolarizing noise.
		Remarkably, whereas measurements in mutually unbiased bases (MUBs) maximize several standard measures of incompatibility for a single qubit, the most incompatible pair according to the two-state RoI-SR is a non-MUB pair.
		This non-MUB optimality persists under probabilistic, jointly measurable, and generalized noise.
		Our results reveal that state restrictions affect not only how many states are needed to detect incompatibility but also which measurement pairs are the most incompatible.
	\end{abstract}
	%--------------------------------------------------

	%--------------------------------------------------
	%--------------------------------------------------
	\section{Introduction}
	In the foundations of quantum physics, measurement incompatibility is one of the fundamental concepts that distinguish quantum theory from classical theory~\cite{HMZ2016,GHKPU2023}.
	Rooted in Heisenberg's work~\cite{H1927}, this concept has traditionally been understood in terms of measurement uncertainty, namely, the operational constraint that certain measurements cannot be performed simultaneously and precisely~\cite{BLPY2016}.
	More recently, measurement incompatibility has also been recognized as a resource for quantum information processing.
	Its role has been investigated in various contexts, including quantum random access codes (QRACs)~\cite{FK2019,C2020,AMCMTB2020,HL2022}, discrimination tasks~\cite{CHT2018,CHT2019,SSC2019,UKSYG2019,OB2019,DTHS2024}, and quantum communication~\cite{GQA2019,dGMNBCR2021,SDDABM2023,MIBOS2024,EPTU2025}.
	In addition, its connections to Bell nonlocality~\cite{WGF2009,BGGK2013,BV2018,PGQ2025},
	steering~\cite{QVB2014,UBGP2015,KHCCB2022},
	and contextuality~\cite{LSW2011,TU2020,BCGKL2022,P2022,SSWSKS2023}
	have been explored.
	Accordingly, various measures to quantify the degree of incompatibility have been proposed~\cite{BH2008,BHSS2013,HSTZ2014,P2015,H2015,DFK2019,HMT2021,TTI2025}.

	Due to its intuitive interpretation as noise tolerance, the robustness of incompatibility (RoI)~\cite{H2015,DFK2019} serves as a standard measure for quantifying measurement incompatibility.
	While the RoI evaluates incompatibility over the entire state space, it is also operationally natural to quantify incompatibility when a restricted set of states is available.
	In this context, several studies have investigated incompatibility under state restrictions~\cite{GQA2019,HMT2021,TTI2025,K2020,LN2021,UKDMTPGB2021,S2026}.
	In particular, Ref.~\cite{HMT2021} quantifies state-restricted incompatibility based on the minimum number of states required to certify incompatibility; fewer states needed to detect incompatibility indicate stronger incompatibility.
	Notably, the authors showed that, as noise is added to the pair $(Z,X)$ of Pauli measurements, this number increases discontinuously at a certain noise threshold.
	This reveals a nontrivial hierarchy in measurement incompatibility arising from state restrictions, while no singular behavior appears in the conventional RoI.
	However, the quantitative characterization of the transitions within this hierarchy remains unresolved.
	For potential applications in quantum information science, it is important to go beyond this qualitative picture and quantify the noise tolerance of incompatibility under state restrictions.

	In this study, we propose a novel incompatibility measure called the \emph{robustness of incompatibility under state restrictions (RoI-SR)}, which incorporates restrictions on the available quantum states into the conventional RoI.
	This measure quantifies how much noise incompatibility can tolerate while remaining detectable with a fixed number of states.
	It thus provides a quantitative characterization of the hierarchy induced by state restrictions.
	In the present work, we investigate this hierarchy for qubit systems.
	We first derive a necessary and sufficient condition for arbitrary pairs of unbiased binary qubit measurements to be compatible on every line segment of the Bloch ball.
	This result provides a state-restricted counterpart to Busch's criterion for ordinary compatibility~\cite{B1986}.
	Applying this condition to binary rank-one PVM pairs, we obtain the two-state RoI-SR under depolarizing noise, which yields the noise threshold for the Pauli $(Z,X)$ pair left undetermined in Ref.~\cite{HMT2021}.
	Remarkably, our results reveal that maximal incompatibility under two-state restrictions is not attained by mutually unbiased bases (MUBs).
	In a single-qubit system, MUB pairs are known to be the most incompatible under several standard incompatibility measures~\cite{BH2008,ULMH2016}, including the conventional RoI~\cite{DFK2019}
	\footnote{
		This statement is not universal over all proposed quantifiers.
		For example, Ref.~\cite{HKR2015} considers robustness against classical noise with a fixed outcome bias, for which the most incompatible pair of binary measurements in a single-qubit system need not be a MUB pair. Because the fixed-bias noise model distinguishes the outcome labels, the resulting quantity can change under a relabeling of the outcomes of a single measurement, and hence does not satisfy monotonicity under classical post-processing.}.
	However, when incompatibility is quantified by the two-state RoI-SR against depolarizing noise, a non-MUB pair turns out to be the most incompatible.
	Finally, we examine the generality of this behavior beyond depolarizing noise.
	We analytically evaluate the RoI-SR for three standard noise models~\cite{DFK2019}: probabilistic, jointly measurable, and generalized noise.
	Non-MUB optimality persists in all three cases, pointing to a universal feature of measurement incompatibility under state restrictions.
	From an operational viewpoint, these results suggest that non-MUB measurements may be more suitable than MUB measurements for exploiting measurement incompatibility in quantum information protocols with restricted state availability.

	%--------------------------------------------------
	\subsection{Main Assumptions and Framework}
	We investigate measurement incompatibility on restricted state sets whose affine hulls are generated by $n$ affinely independent states.
	We propose the \emph{robustness of incompatibility under $n$-state restrictions} (RoI-SR), which quantifies the noise tolerance of incompatibility under such restrictions.
	For each $n$, we denote by $t_n^*$ the largest noise parameter $t$ for which the noisy measurement pair is compatible on every restricted state set of affine dimension $(n-1)$.
	This threshold quantifies the strength of measurement incompatibility detectable using $n$ suitably chosen states in terms of its noise tolerance; a smaller value of $t_n^*$ indicates stronger incompatibility.
	In analogy with previous studies, the RoI-SR is formally defined as $R_n=\frac{1}{t_n^*}-1$, but we mainly study $t_n^*$ throughout this paper.
	Our analysis focuses on pairs of unbiased binary qubit measurements, although the RoI-SR framework extends beyond this particular setting.
	Specifically, we investigate the two-state RoI-SR $t_2^*$ under several standard noise models.

	%--------------------------------------------------
	\subsection{Main Contributions}
	The main contributions of this work are threefold.
	First, we give a formal definition of the RoI-SR and present several of its basic properties.
	Second, we derive a necessary and sufficient condition for arbitrary pairs of unbiased binary qubit measurements to be compatible on every line segment of the Bloch ball (Theorem~\ref{thm:general-line-compatibility}).
	Providing a two-state counterpart to Busch's criterion for ordinary joint measurability, this result completely characterizes when incompatibility can be detected by two states.
	In particular, we show that the compatibility region under two-state restrictions is strictly larger than that for ordinary compatibility, while the two notions coincide whenever at least one measurement is sharp.
	Third, using this characterization, we derive the two-state RoI-SR for binary rank-one PVM pairs under depolarizing noise, including the previously undetermined value for the MUB pair $(Z,X)$~\cite{HMT2021}.
	Remarkably, in contrast to the conventional RoI, the two-state RoI-SR is optimized not by a MUB pair but by a non-MUB pair.
	We further show that non-MUB optimality persists under probabilistic, jointly measurable, and generalized noise.	
	We also investigate incompatibility on individual line segments via semidefinite programming and analytically identify a family of segments asymptotically attaining the exact two-state RoI-SR.
	These results demonstrate that state restrictions affect not only how many states are needed to detect incompatibility but also which measurement pairs are the most incompatible.
	%--------------------------------------------------

	%--------------------------------------------------
	%--------------------------------------------------
	\section{Preliminaries}\label{sec:preliminaries}
	We work in the standard framework of finite-dimensional quantum theory (see, e.g., \cite{NC2010,HZ2011,HIKKO2015,BLPY2016}).
	Let $\mc H\simeq\mathbb C^d$ be a finite-dimensional Hilbert space, $\mathcal L(\mc H)$ denote the space of linear operators on $\mc H$, and $\mathbb I\in \mc L(\mc H)$ the identity operator on $\mc H$.
	A quantum state is described by a density matrix $\rho\in\mathcal L(\mathcal H)$, which is a positive semidefinite operator with unit trace. 
	The quantum state space $\cS(\mc H) \coloneqq \left\{ \rho \in \mathcal L(\mathcal H)
	\mid\rho\geq 0,\ \tr[\rho]=1 \right\}$ is the set of all density matrices on $\mathcal H$.
	A quantum measurement is described by a positive operator-valued measure (POVM) $\mathbf A=\{A(i)\}_{i\in\mc I}$, where $\mc I$ is a finite outcome set, $A(i)\geq 0$, and $\sum_{i\in\mc I}A(i)=\mathbb I$.
	The probability of obtaining outcome $i$ when measuring $\mathbf A$ in a state $\rho$ is given by $\tr[\rho A(i)]$.
	A POVM $\mathbf A=\{A(i)\}_{i\in\mc I}$ is called a projection-valued measure (PVM), also referred to as a sharp measurement, if $A(i)^2=A(i)$ for all $i\in\mc I$.
	Measurements that are not PVMs are called unsharp.
	We denote by $\mc M(\mc H)$ the set of all POVMs on $\mc H$ with finite outcome sets.

	A pair of measurements $(\mathbf{A},\mathbf{B})\in\mc M(\mc H)\times\mc M(\mc H)$, denoted by $\mathbf{A}=\{A(i)\}_{i\in \mc I}$ and $\mathbf{B}=\{B(j)\}_{j\in \mc J}$, is called \textit{compatible} (or \textit{jointly measurable}) if there exists a measurement $\mathbf{G}=\{G(i,j)\}_{(i,j)\in\mc I\times\mc J}\in\mc M(\mc H)$ such that 
	its marginals reproduce the outcome statistics of $\mathbf{A}$ and $\mathbf{B}$ for \emph{every} quantum state:
	\begin{equation}
		\label{eq:incomp}
		\forall\rho\in\mc S(\mc H),\qquad
		\begin{aligned}
			\tr[\rho A(i) ]&=\sum_{j\in\mc J}\tr[\rho G(i,j) ]\quad(\forall i\in \mc I), \\
			\tr[\rho B(j) ]&=\sum_{i\in \mc I}\tr[\rho G(i,j) ]\quad(\forall j\in \mc J). 
		\end{aligned}
	\end{equation}
	Such a measurement $\mathbf{G}$ is often referred to as a \textit{joint measurement} of $(\mathbf{A},\mathbf{B})$~\cite{HMZ2016,GHKPU2023}. 
	If no such measurement exists, $(\mathbf{A},\mathbf{B})$ is called \textit{incompatible}. 
	Note that Eq.~\eqref{eq:incomp} is equivalent to
	\begin{equation*}
		\label{eq:compatibility}
		A(i)=\sum_{j\in \mc J}G(i,j)\quad(\forall i\in \mc I), \quad
		B(j)=\sum_{i\in \mc I}G(i,j)\quad(\forall j\in \mc J).
	\end{equation*}
	A standard example of compatible measurements is commuting POVMs.
	If a measurement pair $(\mathbf{A},\mathbf{B})$ satisfies $[A(i),B(j)]:=A(i)B(j)-B(j)A(i)=0~(\forall i,j)$, then the pair is compatible.
	The converse also holds~\cite{HRS2008,HMZ2016} when either measurement is a PVM.
	On the other hand, a typical example of incompatible measurements is given by PVMs associated with mutually unbiased bases (MUBs)~\cite{S1960,I1981,W1989,MW2026}.
	Let us focus on the case $\mc H=\C^2$ (a single-qubit system) and consider
	the Pauli measurements
	\begin{align*}
		\Azz(\pm)&\coloneqq\frac{1}{2}(\mathbb{I}\pm\sigma_z),\quad
		\Axx(\pm)\coloneqq\frac{1}{2}(\mathbb{I}\pm\sigma_x),
	\end{align*}
	which we refer to as the $(Z,X)$ pair.
	This pair is incompatible because the two measurements do not commute.
	For general POVMs, noncommutativity does not always imply incompatibility.
	A binary qubit measurement
	$\mathbf{A}^{\vec{a}}=\{A^{\vec{a}}(+),A^{\vec{a}}(-)\}$ is called unbiased~\cite{B2009} if it can be written as
	\begin{align}
		\label{eq:unbiased}
		A^{\vec{a}}(\pm)\coloneqq\frac{1}{2}
		\left(
		\mathbb{I}\pm \vec{a}\cdot\vec{\sigma}
		\right),
	\end{align}
	where $\vec{\sigma}\coloneqq(\sigma_x,\sigma_y,\sigma_z)$ and $\vec{a}=(a_x,a_y,a_z)\in\mathbb R^3$ such that $\|\vec{a}\|\leq 1$.
	The measurement is a PVM if and only if $\|\vec{a}\|=1$, and the sharpness of $\mathbf A^{\vec a}$ is quantified by $\|\vec a\|$.
	Busch showed~\cite{B1986} that a pair $(\mathbf{A}^{\vec{a}},\mathbf{A}^{\vec{b}})$ of such measurements is compatible if and only if
	\begin{align}
		\label{ineq:Busch}
		\|\vec{a}+\vec{b}\|+\|\vec{a}-\vec{b}\|\leq 2.
	\end{align}
	In particular, consider the noisy $(Z,X)$ pair
	\begin{align}
		\label{noisy_Pauli_measurement}
		\Az(\pm)&\coloneqq\frac{1}{2}(\mathbb{I}\pm t\sigma_z),\quad
		\Ax(\pm)\coloneqq\frac{1}{2}(\mathbb{I}\pm t\sigma_x),
	\end{align}
	where $t\in[0,1]$ is the noise parameter, with $t=1$ corresponding to the original PVMs and $t=0$ to trivial (uninformative) measurements $\mathbf{T}=\{\mathbb{I}/2,\mathbb{I}/2\}$.
	Busch's criterion shows that the noisy $(Z,X)$ pair is compatible if and only if $t\leq\frac{1}{\sqrt{2}}$, despite being noncommuting for $t>0$.
	This threshold also coincides with the onset of possible Bell-CHSH inequality violations~\cite{CHSH1969,WGF2009}.

	The noisy $(Z,X)$ pair in Eq.~\eqref{noisy_Pauli_measurement} admits a natural interpretation of convex mixing.
	For two measurements $\mathbf A=\{A(i)\}_{i\in\mc I}$ and $\mathbf M=\{M(i)\}_{i\in\mc I}$ with the same outcome set, their convex mixture is defined outcome-wise as $t\mathbf A+(1-t)\mathbf M\coloneqq\{tA(i)+(1-t)M(i)\}_{i\in\mc I}$ for $t\in[0,1]$.
	Let $\mathbf T=\{\mathbb I/2,\mathbb I/2\}$ be the trivial measurement.
	Then the noisy measurements can be written as
	\begin{align*}
		\mathbf A^{t\vec z}
		=t\mathbf A^{\vec z}+(1-t)\mathbf T,
		\quad
		\mathbf A^{t\vec x}
		=t\mathbf A^{\vec x}+(1-t)\mathbf T.
	\end{align*}
	Decreasing $t$ thus corresponds to adding more noise to the original measurements.
	From this viewpoint, the threshold $t=1/\sqrt{2}$ characterizes the noise tolerance of the $(Z,X)$ pair.
	More generally, for an arbitrary measurement pair $(\mathbf A,\mathbf B)$, we consider a pair of noise measurements $(\mathbf M,\mathbf N)$ with the same respective outcome sets $\mc I$ and $\mc J$ as $\mathbf A$ and $\mathbf B$.
	For $t\in[0,1]$, we define the corresponding noisy measurements by
	\begin{align}
		\label{eq:noisy_meas}
		\mathbf A_{t,\mathbf M}
		&\coloneqq t\mathbf A+(1-t)\mathbf M,\quad
		\mathbf B_{t,\mathbf N}
		\coloneqq t\mathbf B+(1-t)\mathbf N.
	\end{align}
	To treat different noise models in a unified manner, we introduce a set $\mc N$ of admissible noise measurement pairs.
	The choice of $\mc N$ specifies the noise model, leading to the following robustness measure~\cite{H2015,DFK2019,HKR2015}.
	
	\begin{dfn}[Robustness of incompatibility (RoI)]\label{RoI}
		Let $\mc N$ be a set of admissible noise measurement pairs containing at least one compatible pair.
		For a measurement pair $(\mathbf A,\mathbf B)$, we define
		\begin{equation*}
			t^*(\mathbf A,\mathbf B;\mc N)
			\coloneqq
			\sup\left\{
			t\in[0,1]\mid
			\exists(\mathbf M,\mathbf N)\in\mc N
			\text{ s.t. }
			(\mathbf A_{t,\mathbf M},\mathbf B_{t,\mathbf N})
			\text{ is compatible}
			\right\}.
		\end{equation*}
		The robustness of incompatibility (RoI) of $(\mathbf A,\mathbf B)$ with respect to $\mc N$ is defined by
		\begin{equation*}
			R(\mathbf A,\mathbf B;\mc N)
			\coloneqq
			\frac{1}{t^*(\mathbf A,\mathbf B;\mc N)}-1.
		\end{equation*}
		Following Ref.~\cite{DFK2019}, we also refer to $t^*(\mathbf A,\mathbf B;\mc N)$ as the RoI.
	\end{dfn}
	
	We adopt the convention $R=\infty$ when $t^*=0$.
	Throughout this paper, we mainly use $t^*$ rather than $R$ to quantify incompatibility.
	A smaller value of $t^*$ indicates stronger incompatibility, since a larger amount of noise is required to make the measurement pair compatible.
	In particular, $t^*=1$ if and only if the original measurement pair is compatible.

	Two important noise models relevant to this work are the \emph{depolarizing noise model} and the \emph{random noise model}~\cite{DFK2019}.
	For a measurement pair $(\mathbf A,\mathbf B)$ with respective outcome sets $\mc I$ and $\mc J$ on a $d$-dimensional Hilbert space, the depolarizing noise model~\cite{CHT2012,HSTZ2014} fixes the noise pair as
	\begin{equation*}
		(\mathbf M^{\mathrm{dep}},\mathbf N^{\mathrm{dep}})
		\coloneqq
		\left(
		\left\{\frac{\tr[A(i)]}{d}\mathbb I\right\}_{i\in\mc I},
		\left\{\frac{\tr[B(j)]}{d}\mathbb I\right\}_{j\in\mc J}
		\right).
	\end{equation*}
	In contrast, the random noise model~\cite{BGGK2013,CS2016} assigns equal probabilities to all outcomes, with the noise pair given by
	\begin{equation*}
		(\mathbf M^{\mathrm{ran}},\mathbf N^{\mathrm{ran}})
		\coloneqq
		\left(
		\left\{\frac{\mathbb I}{|\mc I|}\right\}_{i\in\mc I},
		\left\{\frac{\mathbb I}{|\mc J|}\right\}_{j\in\mc J}
		\right).
	\end{equation*}
	In each model, the admissible noise set consists of the single noise pair specified above, and the corresponding robustness measure is called the \emph{depolarizing robustness} or the \emph{random robustness}, respectively.
	For unbiased binary qubit measurements, these two noise models coincide:
	\[
	M^{\mathrm{dep}}(\pm)
	=
	M^{\mathrm{ran}}(\pm)
	=
	\frac{\mathbb I}{2}.
	\]
	Hence the noisy $(Z,X)$ pair in Eq.~\eqref{noisy_Pauli_measurement} arises from either noise model, and its depolarizing and random robustness are both equal to $1/\sqrt{2}$.

	Finally, we recall some resource-theoretic properties
	of the RoI.
	A classical post-processing of a measurement
	$\mathbf A=\{A(i)\}_{i\in\mc I}$ is specified by conditional
	probabilities $q(i'|i)$ and yields a measurement
	$\widetilde{\mathbf A}=\{\widetilde A(i')\}_{i'\in\mc I'}$
	defined by
	\begin{equation*}
		\widetilde A(i')
		\coloneqq
		\sum_{i\in\mc I}q(i'|i)A(i).
	\end{equation*}
	For a measurement pair, different post-processings may be
	applied to the two measurements.
	A quantum pre-processing is described in the Heisenberg picture by a completely positive unital map $\Lambda:\mc L(\mc H)\to\mc L(\mc H)$.
	We denote the corresponding Schr\"odinger-picture channel by $\Lambda^\dagger$, defined through $\tr[\rho\,\Lambda(X)]=\tr[\Lambda^\dagger(\rho)\,X]$ for all $\rho\in\mc S(\mc H)$ and $X\in\mc L(\mc H)$.
	The action of $\Lambda$ on a measurement $\mathbf A$ is defined by
	\[
	\Lambda(\mathbf A)
	\coloneqq
	\{\Lambda(A(i))\}_{i\in\mc I}.
	\]
	For a measurement pair, the same map $\Lambda$ is applied to both measurements.
	Both classical post-processing and quantum pre-processing preserve measurement compatibility~\cite{HMZ2016,H2015,DFK2019,HKR2015,BCZ2020}.
	Accordingly, provided that the admissible noise model is preserved under the corresponding operation, the RoI satisfies the monotonicity relations
	\begin{align*}
		t^*(\widetilde{\mathbf A},\widetilde{\mathbf B};\mc N)
		\geq t^*(\mathbf A,\mathbf B;\mc N),\quad
		t^*(\Lambda(\mathbf A),\Lambda(\mathbf B);\mc N)
		\geq t^*(\mathbf A,\mathbf B;\mc N).
	\end{align*}
	Likewise, when the admissible noise set $\mc N$ is convex and independent of the measurement pair, the RoI $R=\frac{1}{t^*}-1$ is convex in the measurement pair~\cite{H2015,DFK2019}.
	These structural properties depend on the choice of noise model and need not hold for an arbitrary $\mc N$.

    %--------------------------------------------------
	%--------------------------------------------------
	\section{Robustness of incompatibility under \texorpdfstring{$n$}{n}-state restrictions}\label{subsec:RoI-SR}
	
	Measurement incompatibility is conventionally defined on the entire state space (see Eq.~\eqref{eq:incomp}).
	In contrast, Heinosaari et al.~\cite{HMT2021} introduced the notion of incompatibility restricted to a subset of quantum states.
	This provides an operational perspective on measurement incompatibility, particularly in addressing how many states are needed to detect incompatibility.
	Such restrictions are also practically relevant when experimental limitations constrain the set of states that can be prepared.
	In the following, we fix the Hilbert space $\mc H$ and write $\mc S$ for $\mc S(\mc H)$ whenever there is no risk of confusion.
	Formally, state-restricted (in)compatibility is defined as follows.
	\begin{dfn}[$\cS_0$-(in)compatibility]
		Let $\cS_0\subseteq\cS$.
		A pair of measurements $(\mathbf A,\mathbf B)$, where $\mathbf A=\{A(i)\}_{i\in\mc I}$ and $\mathbf B=\{B(j)\}_{j\in\mc J}$, is called $\cS_0$-compatible if there exists a measurement $\mathbf G=\{G(i,j)\}_{(i,j)\in\mc I\times\mc J}$ such that
		\begin{equation}
			\label{dfn:S0compatibility}
			\forall\rho\in\mc S_0,\qquad
			\begin{aligned}
				\tr[\rho A(i)]&=\sum_{j\in\mc J}\tr[\rho G(i,j)]\quad(\forall i\in\mc I),\\
				\tr[\rho B(j)]&=\sum_{i\in\mc I}\tr[\rho G(i,j)]\quad(\forall j\in\mc J).
			\end{aligned}
		\end{equation}
		Otherwise, the pair $(\mathbf A,\mathbf B)$ is called $\cS_0$-incompatible.
	\end{dfn}
	Since the conditions in Eq.~\eqref{dfn:S0compatibility} are affine in the state, $\cS_0$-compatibility depends only on the affine hull of $\cS_0$.
	Thus, if $\dim\aff\cS_0+1=n$, it suffices to verify the marginal conditions on $n$ affinely independent states in $\cS_0$.
	In particular, for a line segment $\cS_0=\conv\{\rho_1,\rho_2\}$, it suffices to verify the marginal conditions at its two endpoints.
	Since restricting the available states weakens the compatibility conditions, an originally incompatible measurement pair may become $\cS_0$-compatible.
	In fact, if $\cS_0$ consists of a single state, any measurement pair is $\cS_0$-compatible.
	We also recall some structural properties of $\cS_0$-compatibility.
	If a measurement pair $(\mathbf A,\mathbf B)$ is $\cS_0$-compatible, then any pair obtained by classical post-processings of $\mathbf A$ and $\mathbf B$ is again $\cS_0$-compatible.
	Likewise, convex mixtures of $\cS_0$-compatible pairs remain $\cS_0$-compatible.
	Under quantum pre-processing, if $(\mathbf A,\mathbf B)$ is $\cS'_0$-compatible and $\Lambda^\dagger(\cS_0)\subseteq\cS'_0$, then $(\Lambda(\mathbf A),\Lambda(\mathbf B))$ is $\cS_0$-compatible.
	These properties follow directly by applying the corresponding operations to the joint measurements.

	From an operational perspective, it is natural to quantify how much noise measurement incompatibility can tolerate while remaining detectable using a fixed number of states~\cite{HMT2021}.
	Suppose that we are allowed to use $n$ affinely independent states, corresponding to a restricted state set $\cS_0^n\subseteq\cS$ with $\dim\aff\cS_0^n+1=n$.
	Combining the notion of $\cS_0$-compatibility with the ordinary RoI in Definition~\ref{RoI}, we introduce a robustness measure to quantify the strength of incompatibility detectable with $n$ states.
	The key idea is to require the noisy measurements to be compatible on every such restricted state set, using a common choice of admissible noise.
	%%%%%%%%%%%%%%%%%
	\begin{dfn}[Robustness of incompatibility under state restrictions (RoI-SR)]\label{def:RoI}
		Let $\mc N$ be a set of admissible noise measurement pairs containing at least one compatible pair.
		For a measurement pair $(\mathbf A,\mathbf B)$ and an integer $n\in\{1,\ldots, d^2\}$, we define
		\begin{align*}
			t_n^*(\mathbf A,\mathbf B;\mc N)
			\coloneqq
			\sup
			\left\{
			t\in[0,1]
			\ \middle|\
			\begin{aligned}
				&\exists(\mathbf M,\mathbf N)\in\mc N
				\text{ s.t. }
				(\mathbf A_{t,\mathbf M},\mathbf B_{t,\mathbf N})
				\text{ is $\cS_0^n$-compatible}\\
				&\text{for every }
				\cS_0^n\subseteq\cS
				\text{ with }
				\dim\aff\cS_0^n+1=n
			\end{aligned}
			\right\}.
		\end{align*}
		The robustness of incompatibility under $n$-state restrictions (RoI-SR) is defined by
		\begin{equation*}
			R_n(\mathbf A,\mathbf B;\mc N)
			\coloneqq
			\frac{1}{t_n^*(\mathbf A,\mathbf B;\mc N)}-1.
		\end{equation*}
		As in the unrestricted case, we also refer to $t_n^*(\mathbf A,\mathbf B;\mc N)$ as the RoI-SR.
	\end{dfn}
	%%%%%%%%%%%%%%%%
	An $n$-state restriction refers to a restricted state set whose affine hull is generated by $n$ affinely independent states.
		For all the noise models considered below, the admissible noise set is compact, and the supremum in the definition is attained.
	Throughout this paper, we mainly use $t_n^*$ rather than $R_n$ to quantify incompatibility under state restrictions.
	The operational meaning of $t_n^*$ can be understood as follows.
	For any $t>t_n^*$ and every admissible noise pair $(\mathbf M,\mathbf N)\in\mc N$, there exists a restricted state set $\cS_0^n\subseteq\cS$ with $\dim\aff\cS_0^n+1=n$ such that the noisy pair $(\mathbf A_{t,\mathbf M},\mathbf B_{t,\mathbf N})$ is $\cS_0^n$-incompatible.
	In other words, for any admissible noise pair, incompatibility can be detected by tailoring the choice of $n$ states to the particular noise.
	Conversely, for $t\le t_n^*$, an appropriate choice of admissible noise makes the noisy pair compatible on every $n$-state restriction, provided that $\mc N$ is convex.
	A smaller value of $t_n^*$ thus indicates stronger incompatibility detectable with $n$ states, reflecting its greater tolerance to noise.
	In particular, $t_n^*=1$ if and only if the original measurement pair is compatible on all such restrictions.
	The dependence of the RoI-SR on the number of available states is characterized by the hierarchy
	\begin{equation*}
		1=t_1^*\geq t_2^*\geq\cdots\geq t_{d^2}^*=t^*,
	\end{equation*}
	where $t^*$ is the ordinary RoI.
	The equality $t_1^*=1$ follows from compatibility on any single state, while $t_{d^2}^*=t^*$ holds because $d^2$ affinely independent states span the entire state space.
	This hierarchy reflects the fact that incompatibility detectable with $n$ states is also detectable with $n+1$ states.
	In particular, the gap $t_n^*-t_{n+1}^*$ quantifies the improvement in noise tolerance achieved by increasing the number of available states from $n$ to $n+1$.

	Finally, under the same assumptions on the admissible noise model as in the unrestricted case, the RoI-SR inherits monotonicity under classical post-processing and quantum pre-processing.
	For quantum pre-processing, this follows from the fact that the dual channel $\Lambda^\dagger$ cannot increase the affine dimension of a restricted state set.
	Likewise, when the admissible noise set $\mc N$ is convex and independent of the measurement pair, $R_n$ is convex in the measurement pair~\cite{H2015,DFK2019}.

	%--------------------------------------------------
	%--------------------------------------------------
	\section{Line-segment compatibility of unbiased binary qubit measurements}\label{sec:line-compatibility}
	
	We now focus on the RoI-SR for pairs of unbiased binary qubit measurements defined in Eq.~\eqref{eq:unbiased}.
	Since the qubit state space $\mc S \coloneqq \mc S(\C^2)$ is the Bloch ball in $\R^3$ and has affine dimension three, the hierarchy established above reduces to
	\begin{equation*}
		1=t_1^*\geq t_2^*\geq t_3^*\geq t_4^*=t^*.
	\end{equation*}
	It was shown in Ref.~\cite{HMT2021} that incompatibility of any pair of binary qubit measurements can be detected by at most three affinely independent states.
	Consequently, the $n=3$ RoI-SR coincides with the ordinary RoI, i.e., $t_3^*=t^*$.
	Hence, the only nontrivial case in which the RoI-SR can differ from the ordinary RoI is $n=2$, corresponding to line-segment restrictions of the Bloch ball.

	%--------------------------------------------------
	\subsection{A general criterion for line-segment compatibility}
	
	We first give a complete characterization of compatibility under two-state restrictions for pairs of unbiased binary qubit measurements.
	Recall that Busch's criterion~\eqref{ineq:Busch} provides a necessary and sufficient condition for a pair $(\mathbf A^{\vec a},\mathbf A^{\vec b})$ to be compatible on the entire state space.
	The following theorem establishes a corresponding criterion for compatibility on every line segment of the Bloch ball (see Appendix~\ref{app:line-seg-comp} for the proof).
	\begin{thm}
		\label{thm:general-line-compatibility}
		A pair of unbiased binary qubit measurements $(\mathbf A^{\vec a},\mathbf A^{\vec b})$ is $\cS_0^{\mathrm{line}}$-compatible for every line segment $\cS_0^{\mathrm{line}}\subseteq\mc S$ if and only if
		\begin{equation}
			\begin{aligned}
				\|\vec a+\vec b\|&\leq1+\vec a\cdot\vec b+\sqrt{(1-\|\vec a\|^2)(1-\|\vec b\|^2)},\\
				\|\vec a-\vec b\|&\leq1-\vec a\cdot\vec b+\sqrt{(1-\|\vec a\|^2)(1-\|\vec b\|^2)}.
			\end{aligned}
			\label{eq:general-line-criterion}
		\end{equation}
	\end{thm}
	
	%%%%%%%%%%%
	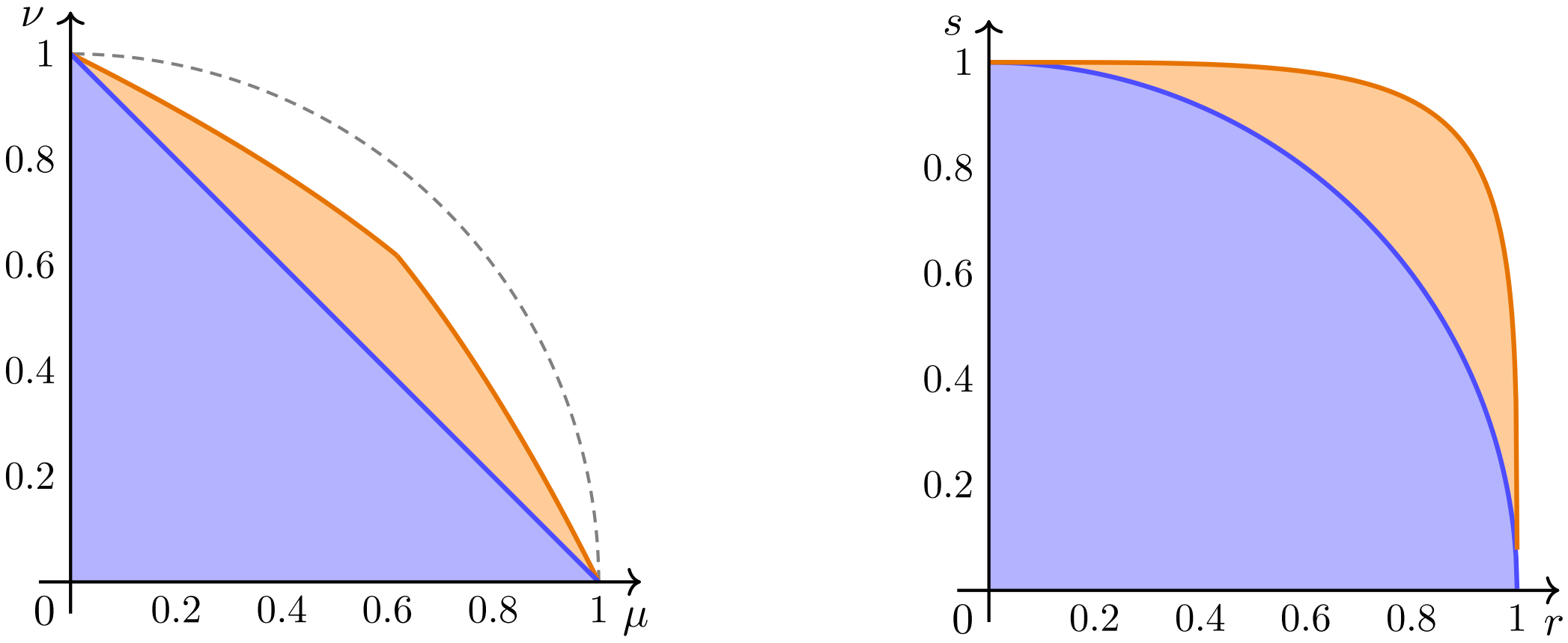
\begin{figure}[t]
		\centering
		% (a) Equal sharpness
		\begin{subfigure}[t]{0.46\linewidth}
			\centering
			\begin{tikzpicture}
				
				\pgfmathsetmacro{\crosspoint}{(sqrt(5)-1)/2}
				
				\begin{axis}[
					label style={font=\small},
					tick label style={font=\small},
					axis lines=middle,
					axis line style={->, thick},
                    axis on top=true,grid=none,
                    major tick length=0pt,
                    minor tick length=0pt,
					xlabel={$\mu$},
					ylabel={$\nu$},
					xlabel style={
						at={(axis cs:1.07,-0.02)},anchor=north
					},
					ylabel style={
						at={(axis cs:-0.02,1.07)},anchor=east
					},
					xmin=-0.06, xmax=1.08,
					ymin=-0.06, ymax=1.08,
					xtick={0.2,0.4,0.6,0.8,1},
					ytick={0.2,0.4,0.6,0.8,1},
					minor tick num=1,
					tick align=inside,
					axis equal image,
					width=\linewidth,
					height=\linewidth,
					samples=200,
					clip=false
					]
					
					\addplot[draw=none,name path=bottom,domain=0:1]
					{0};
					
					\addplot[draw=none,name path=linear,domain=0:1]
					{1-x};
					
					\addplot[draw=none,name path=lower,domain=0:1]
					{min(sqrt(1-x),1-x^2)};
					
					\addplot[blue!30]
					fill between[of=bottom and linear];
					
					\addplot[orange!40]
					fill between[of=linear and lower];
					
					% Boundary of physically allowed parameters
					\addplot[
					gray, thick, densely dashed,
					domain=0:90, samples=100
					] ({cos(x)},{sin(x)});
					
					% Line-segment compatibility boundary
					\addplot[
					orange!90!black, very thick,
					domain=0:\crosspoint
					] {sqrt(1-x)};
					
					\addplot[
					orange!90!black, very thick,
					domain=\crosspoint:1
					] {1-x^2};
					
					% Ordinary compatibility boundary
					\addplot[
					blue!70, very thick,
					domain=0:1
					] {1-x};
					\draw (axis cs:0,0) node[below left] {$0$};
				\end{axis}
			\end{tikzpicture}
			\caption{Equal sharpness}
			\label{fig:line-region}
		\end{subfigure}
		\hfill
		% (b) Orthogonal Bloch vectors
		\begin{subfigure}[t]{0.46\linewidth}
			\centering
			\begin{tikzpicture}
				\begin{axis}[
					label style={font=\small},
					tick label style={font=\small},
					axis lines=middle,
					axis line style={->, thick},
                    axis on top=true,grid=none,
                    major tick length=0pt,
                    minor tick length=0pt,
					xlabel={$r$},
					ylabel={$s$},
					xlabel style={
						at={(axis cs:1.07,-0.02)},anchor=north
					},
					ylabel style={
						at={(axis cs:-0.02,1.07)},anchor=east
					},
					xmin=-0.06, xmax=1.08,
					ymin=-0.06, ymax=1.08,
					xtick={0.2,0.4,0.6,0.8,1},
					ytick={0.2,0.4,0.6,0.8,1},
					minor tick num=1,
					tick align=inside,
					axis equal image,
					width=\linewidth,
					height=\linewidth,
					domain=0:1,
					samples=500,
					clip=false,
					declare function={
						f(\x)=sqrt(max(0,1-\x^2));
						g(\x)=sqrt(max(0,
						((1+sqrt((1-\x^2)*(1+\x^2-\x^4)))
						/(2-\x^2))^2-\x^2));
					}
					]
					
					\addplot[draw=none,name path=bottom] {0};
					\addplot[draw=none,name path=inner] {f(x)};
					\addplot[draw=none,name path=outer] {g(x)};

                    \addplot[orange!40]
					fill between[of=inner and outer];
                    
					\addplot[blue!30]
					fill between[of=bottom and inner];

					\addplot[blue!70,very thick] {f(x)};
					\addplot[orange!90!black,very thick] {g(x)};
					\draw (axis cs:0,0) node[below left] {$0$};
				\end{axis}
			\end{tikzpicture}
			\caption{Noisy $(Z,X)$ pair}
			\label{fig:orthogonal-line-compatibility}
		\end{subfigure}
		
		\caption{
			Comparison of ordinary and line-segment compatibility regions for unbiased binary qubit measurements.
			(a) Measurements with equal sharpness $\|\vec a\|=\|\vec b\|$, using the coordinates $\mu=\|\vec a+\vec b\|/2$ and $\nu=\|\vec a-\vec b\|/2$.
			The dashed arc bounds the physically allowed region $\mu^2+\nu^2\leq1$ in the first quadrant.
			(b) The noisy $(Z,X)$ pair $(\mathbf A^{r\vec z},\mathbf A^{s\vec x})$, with $r,s\in[0,1]$.
			In both panels, the blue region represents ordinary compatibility, while the blue and orange regions together correspond to line-segment compatibility.
			Measurement pairs in the orange region are incompatible, but their incompatibility cannot be detected with any two states; three states are necessary.
		}
		\label{fig:compatibility-regions}
	\end{figure}
	%%%%%%%%%%%

	It is instructive to compare the line-segment compatibility	criterion in Theorem~\ref{thm:general-line-compatibility} with Busch's criterion~\eqref{ineq:Busch} for ordinary compatibility.
	To this end, we introduce
	\[
	\Delta := \sqrt{(1-\|\vec a\|^2)(1-\|\vec b\|^2)}.
	\]
	Using Lagrange's identity $\|\vec a\times\vec b\|^2=\|\vec a\|^2\|\vec b\|^2-(\vec a\cdot\vec b)^2$, we can rewrite Eqs.~\eqref{ineq:Busch} and \eqref{eq:general-line-criterion} respectively as
	\begin{align}
		\|\vec a\times\vec b\|^2 &\leq \Delta^2,
		\label{eq:busch-cross-product}
		\\
		\|\vec a\times\vec b\|^2 &\leq \Delta^2+\Delta\left[\Delta+2\left(1-|\vec a\cdot\vec b|\right)\right].
		\label{eq:line-cross-product}
	\end{align}
	When at least one of the measurements is sharp ($\|\vec a\|=1$ or $\|\vec b\|=1$), we have $\Delta=0$ and both criteria reduce to $\vec a\times\vec b=\vec 0$, i.e., the two Bloch vectors are collinear.
	In particular, ordinary compatibility is equivalent to compatibility on every line segment, meaning that any incompatibility can be detected with only two states.
	We thus obtain the following corollary.

	\begin{cor}
		\label{cor:sharp-line-compatibility}
		Let $(\mathbf A^{\vec a},\mathbf A^{\vec b})$ be a pair of unbiased binary qubit measurements, at least one of which is sharp.
		Then the following conditions are equivalent:
		\begin{enumerate}
			\item[(i)] The pair is compatible in the usual sense.
			\item[(ii)] The pair is compatible on every line segment.
			\item[(iii)] The Bloch vectors $\vec a$ and $\vec b$ are collinear.
		\end{enumerate}
	\end{cor}

	In contrast, when both measurements are unsharp ($\|\vec a\|,\|\vec b\|<1$), we have $\Delta>0$ and $|\vec a\cdot\vec b|\leq\|\vec a\|\|\vec b\|<1$.
	Hence, the right-hand side of Eq.~\eqref{eq:line-cross-product} is strictly larger than that of Eq.~\eqref{eq:busch-cross-product}.
	This difference provides a quantitative insight into the hierarchy of incompatibility induced by state restrictions.
	In particular, measurement pairs that are incompatible in the usual sense can nevertheless be compatible on every line segment.
	To illustrate this distinction more concretely, let us consider the case where the two measurements have equal sharpness $\|\vec a\|=\|\vec b\|$.
	This case will also play a central role in our analysis of the RoI-SR.
	Using the identity
	\begin{equation*}
		1\pm\vec a\cdot\vec b+\sqrt{(1-\|\vec a\|^2)(1-\|\vec b\|^2)}
		=2-\frac{1}{2}\|\vec a\mp\vec b\|^2,
	\end{equation*}
	we find from Theorem~\ref{thm:general-line-compatibility} that the pair is compatible on every line segment if and only if
	\begin{equation}
		2\|\vec a+\vec b\|+\|\vec a-\vec b\|^2\leq4,\quad
		2\|\vec a-\vec b\|+\|\vec a+\vec b\|^2\leq4.
		\label{eq:exact-line-region}
	\end{equation}
	In terms of the coordinates $\mu=\|\vec a+\vec b\|/2$ and $\nu=\|\vec a-\vec b\|/2$, Busch's criterion~\eqref{ineq:Busch} reduces to the linear inequality $\mu+\nu\leq1$, whereas Eq.~\eqref{eq:exact-line-region} gives the two quadratic inequalities
	\begin{equation}
		\mu+\nu^2\leq1,\quad \nu+\mu^2\leq1.
	\end{equation}
	As illustrated in Fig.~\ref{fig:compatibility-regions}(\subref{fig:line-region}), the latter characterize a strictly larger region, including incompatible measurement pairs whose incompatibility cannot be detected with any two states (the orange region).
	For such pairs, three states are necessary and sufficient to detect incompatibility, leading to a strict gap in the RoI-SR hierarchy $( 1= )\  t_2^*>t_3^*\ ( =t^* ) $.
	As a second example, we consider the noisy $(Z,X)$ pair $(\mathbf A^{r\vec z},\mathbf A^{s\vec x})$ with independently varying sharpness parameters $r,s\in[0,1]$.
	Theorem~\ref{thm:general-line-compatibility} shows that the pair is compatible on every line segment if and only if
	\begin{equation}
		\sqrt{r^2+s^2}\leq1+\sqrt{(1-r^2)(1-s^2)}.
		\label{eq:orthogonal-line-criterion}
	\end{equation}
	On the other hand, Busch's criterion~\eqref{ineq:Busch} for the same pair reduces to $r^2+s^2\leq1$.
	The two compatibility regions are compared in Fig.~\ref{fig:compatibility-regions}(\subref{fig:orthogonal-line-compatibility}).
	The need for three states to detect incompatibility is not restricted to measurements with equal sharpness, and thus is a more general phenomenon (see the orange region away from the diagonal $r=s$).

	%-------------------------------------------------
	\subsection{RoI-SR against depolarizing and random noise}
	\label{subsec:RoI-SR_dep_ran}
	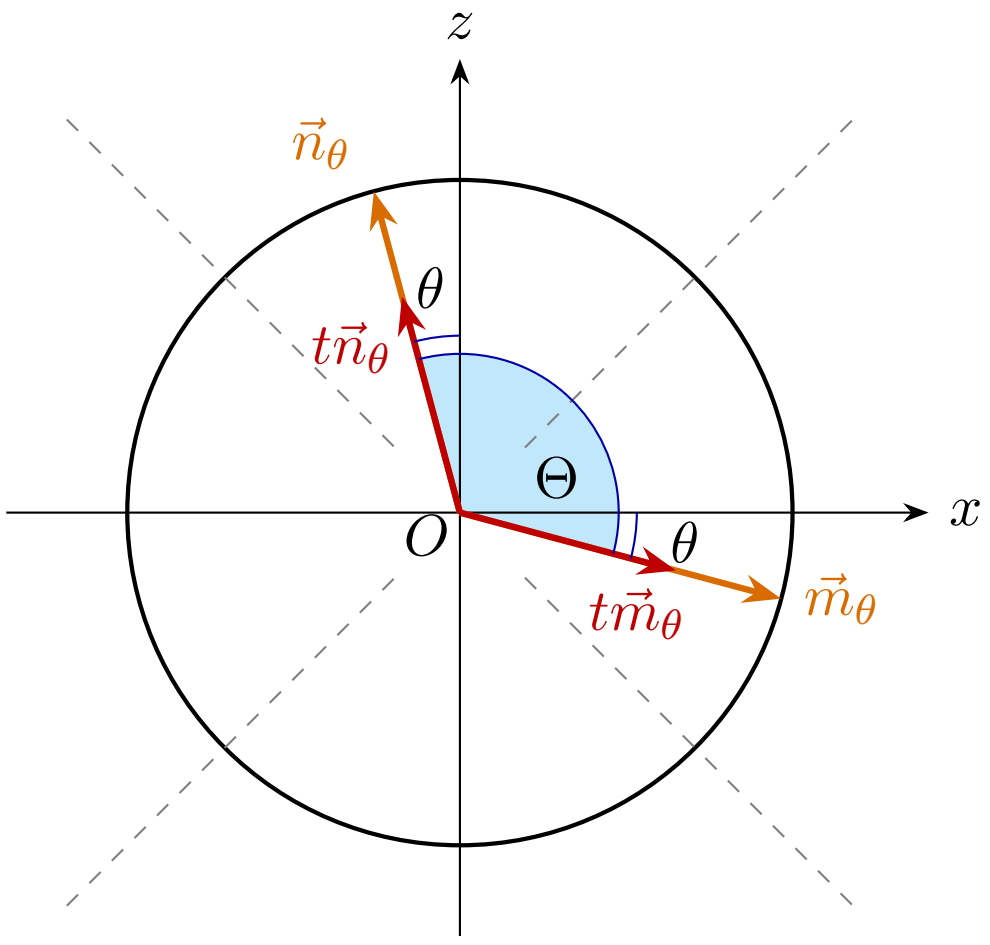
\begin{figure}[h]
		\centering
		\begin{tikzpicture}[
			>=Stealth,
			vec/.style={very thick,-{Stealth[length=2.5mm]}}
			]
			\def\R{2.2}
			
			\fill[cyan!22] (0,0) -- (-15:1.05)
			arc[start angle=-15,end angle=105,radius=1.05] -- cycle;
			
			\draw[thick] (0,0) circle (\R);
			\draw[dashed,gray] (-2.6,-2.6) -- (-0.43,-0.43);
			\draw[dashed,gray] (0.43,0.43) -- (2.6,2.6);
			\draw[dashed,gray] (-2.6,2.6) -- (-0.43,0.43);
			\draw[dashed,gray] (0.43,-0.43) -- (2.6,-2.6);
			
			\draw[->] (-3,0) -- (3.1,0) node[right] {$x$};
			\draw[->] (0,-2.8) -- (0,3) node[above] {$z$};
			
			\draw[vec,orange!85!black] (0,0) -- (105:\R)
			node[above left] {$\vec{n}_{\theta}$};
			\draw[vec,orange!85!black] (0,0) -- (-15:\R)
			node[right] {$\vec{m}_{\theta}$};
			
			\draw[vec,red!75!black] (0,0) -- (105:1.48);
			\draw[vec,red!75!black] (0,0) -- (-15:1.48);
			\node[text=red!75!black, xshift=2.2pt] at (126:1.35) {$t\vec{n}_{\theta}$};
			\node[text=red!75!black,yshift=4.3pt] at (-35:1.43) {$t\vec{m}_{\theta}$};
			
			\draw[blue!65!black] (90:1.17)
			arc[start angle=90,end angle=105,radius=1.17];
			\draw[blue!65!black] (-15:1.17)
			arc[start angle=-15,end angle=0,radius=1.17];
			\draw[blue!65!black] (-15:1.05)
			arc[start angle=-15,end angle=105,radius=1.05];
			
			\node at (97.5:1.50) {$\theta$};
			\node at (-7.5:1.50) {$\theta$};
			\node at (20:0.68) {$\Theta$};
			
			\node at (-0.22,-0.15) {$O$};
		\end{tikzpicture}
		\caption{Bloch-vector representation of a pair of rank-one qubit PVMs under depolarizing noise.}
		\label{fig:SMP2}
	\end{figure}
	We now apply Theorem~\ref{thm:general-line-compatibility} to evaluate the RoI-SR $t_2^*$ for binary rank-one qubit PVM pairs under depolarizing noise.
	Recall that the depolarizing and random noise models coincide for unbiased binary qubit measurements.
	For later convenience, we parametrize any noncommuting binary rank-one qubit PVM pair, up to unitary transformations and outcome relabelings, as
	\begin{align}
		\Axxt(\pm)
		&=\frac{1}{2}\left(\mathbb I\pm\vec m_\theta\cdot\vec\sigma\right),\quad
		\Azzt(\pm)
		=\frac{1}{2}\left(\mathbb I\pm\vec n_\theta\cdot\vec\sigma\right),
		\label{eq:noisy-nonMUB-exact0}
	\end{align}
	where
	\begin{align*}
		\vec m_\theta&=\cos\theta\,\vec x-\sin\theta\,\vec z,\quad
		\vec n_\theta=-\sin\theta\,\vec x+\cos\theta\,\vec z
		\qquad \left(0\leq\theta<\frac{\pi}{4}\right).
	\end{align*}
	The opening angle $\Theta$ between the two Bloch vectors (see Fig.~\ref{fig:SMP2}) is given by
	\begin{equation*}
		\Theta\coloneqq\arccos(\vec m_\theta\cdot\vec n_\theta)
		=2\theta+\frac{\pi}{2}
		\qquad\left(\frac{\pi}{2}\leq\Theta<\pi\right).
	\end{equation*}
	Under depolarizing noise, the corresponding noisy measurements are 
	\begin{align}
		\Axt(\pm)
		&=\frac{1}{2}\left(\mathbb I\pm t\vec m_\theta\cdot\vec\sigma\right),\quad
		\Azt(\pm)
		=\frac{1}{2}\left(\mathbb I\pm t\vec n_\theta\cdot\vec\sigma\right).
		\label{eq:noisy-nonMUB-exact}
	\end{align}
	Since both measurements have equal sharpness $t$, applying Eq.~\eqref{eq:exact-line-region} yields the following theorem (see Appendix~\ref{sec:prf_RoI-SR_PVM} for the proof).
	
	\begin{thm}
		\label{thm:exact-RoISR-theta}
		For the binary rank-one PVM pair $(\Axxtb,\Azztb)$ with opening angle $\Theta\in[\pi/2,\pi)$, the RoI-SR under depolarizing (or random) noise is given by
		\begin{equation}
			t_2^*(\Theta)
			=
			\frac{
				-\cos(\frac{\Theta}{2})
				+
				\sqrt{1+3\sin^2(\frac{\Theta}{2})}
			}{
				2\sin^2(\frac{\Theta}{2})
			}.
			\label{eq:exact-RoISR-theta}
		\end{equation}
		Its minimum is
		\begin{equation}
			\min_{\Theta\in[\pi/2,\pi)}t_2^*(\Theta)
			=
			\frac{\sqrt{3}}{2},
			\label{eq:exact-global-minimum}
		\end{equation}
		which is attained at the non-MUB angle
		\begin{equation}
			\Theta_*
			=
			2\arccos\frac{1}{\sqrt{3}}.
			\label{eq:exact-optimal-angle}
		\end{equation}
	\end{thm}
	
	In particular, for the MUB pair $(Z,X)$ corresponding to $\Theta=\pi/2$, Eq.~\eqref{eq:exact-RoISR-theta} gives
	\begin{equation*}
		t_2^*(\Azzb,\Axxb)
		=
		\frac{\sqrt{10}-\sqrt{2}}{2}\simeq0.874.
	\end{equation*}
	This gives the exact value of the noise threshold identified in Ref.~\cite{HMT2021}, at which the minimum number of states required to detect incompatibility changes from two to three.

	%%%%%%%%%%%%%%%%%%
	\begin{figure}[H]
		\centering
		\begin{tikzpicture}
			\begin{axis}[
				width=10cm,
				height=7.5cm,
				xlabel={$\Theta$ (Degree)},
				ylabel={Noise parameter $t$},
				xmin=90, xmax=180,
				ymin=0.70, ymax=1.00, 
				grid=both,
				major grid style={line width=.2pt,draw=gray!50},
				tick label style={font=\normalsize},
				label style={font=\normalsize},
				legend pos=south east, 
				extra x ticks={109.471},
				extra x tick labels={$\Theta_*$},
				extra tick style={
					tick label style={font=\normalsize, color=blue}
				},
				clip=false,
				xticklabel={$\pgfmathprintnumber[fixed,precision=0]{\tick}^\circ$},
				]
				
				\addplot [
				domain=90:180,
				samples=100,
				thick,
				color=orange,
				] 
				{ (-cos(x/2) + sqrt( 3*pow(sin(x/2), 2) + 1 )) / ( 2*pow(sin(x/2), 2) ) };
				\addlegendentry{RoI-SR $t^*_2(\Theta)$} 
				
				\addplot [
				domain=90:180,
				samples=100,
				thick,dashdotted,
				color=green,
				] 
				{ 1 / (cos(x/2) + sin(x/2)) };
				\addlegendentry{RoI $t^*_{\mathrm{RoI}}(\Theta)$}
				
				\draw [dashed, thick, draw=blue!70] (axis cs:109.471, 0.70) -- (axis cs:109.471, 1.00);
				
				\node [below=12pt, font=\large, color=black] at (axis cs:88, 0.703) {MUB $(\Theta=90^\circ)$};
				
				\addplot[mark=square*, mark size=2pt, color=black] coordinates {(90, 0.874032)};
				\addplot[mark=square*, mark size=2pt, color=black] coordinates {(90, 0.7071)};
				\addplot[mark=*, mark size=2pt, color=blue] coordinates {(109.471, 0.717439)};
				\addplot[mark=*, mark size=2pt, color=blue] coordinates {(109.471, 0.866025)};
				
			\end{axis}
		\end{tikzpicture}
		\caption{
			Comparison of RoI and RoI-SR under depolarizing noise.
			The separation between the two curves provides a quantitative characterization of the hierarchy of incompatibility induced by state restrictions.
			While RoI is minimized at $\Theta=90^\circ$, corresponding to the MUB pair, RoI-SR is minimized at
			$\Theta_*=2\arccos(\frac{1}{\sqrt{3}})\simeq109.471^\circ$, corresponding to a non-MUB pair.
			Thus, under two-state restrictions, the most incompatible pair is non-MUB. 
		}
		\label{fig:comparison_dep}
	\end{figure}
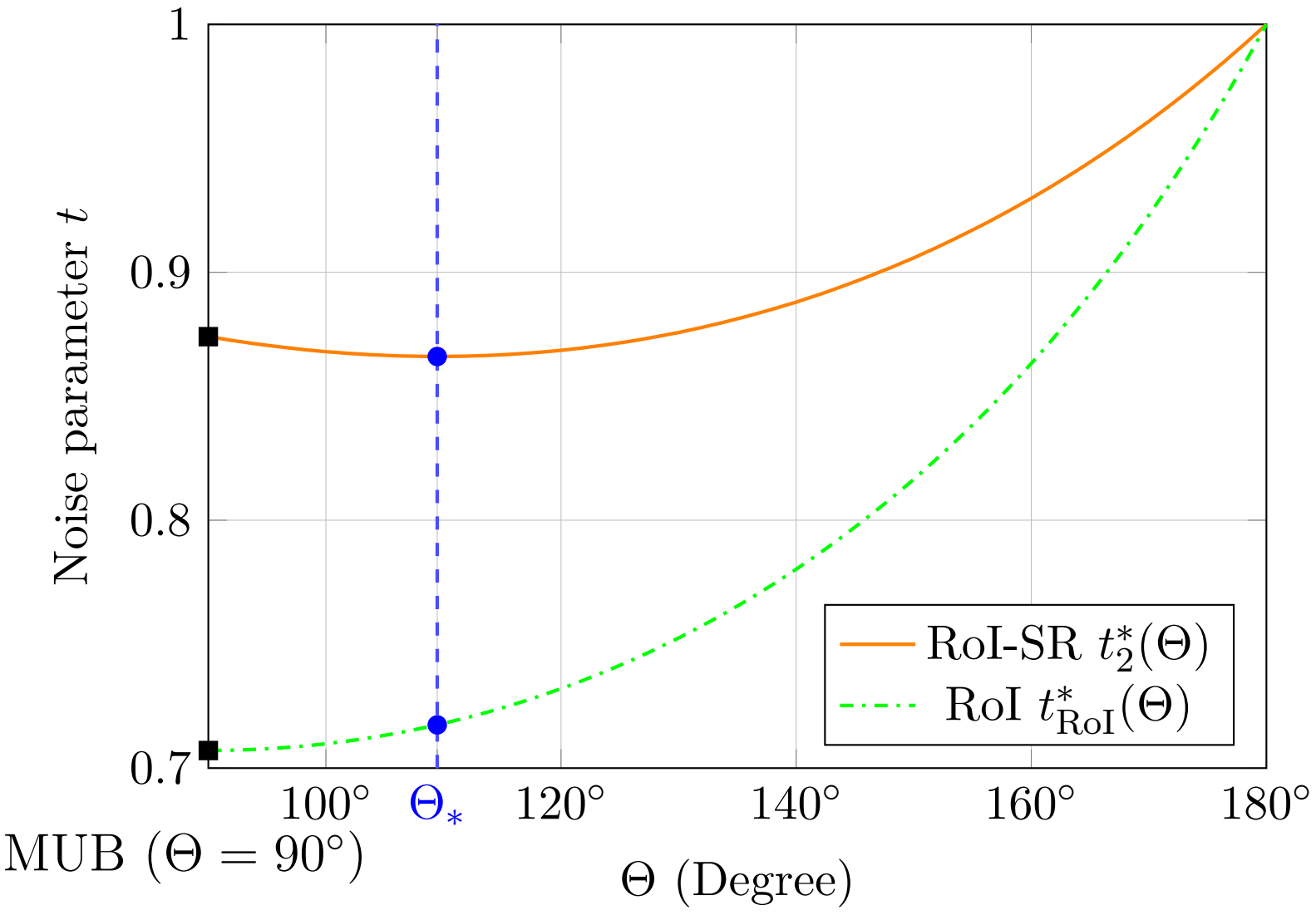
	\FloatBarrier
	%%%%%%%%%%%%%%%%%%

	To understand how state restrictions influence the dependence of incompatibility on the opening angle, we recall the ordinary RoI for the PVM pair in Eq.~\eqref{eq:noisy-nonMUB-exact0} under depolarizing noise~\cite{DFK2019}:
	\begin{equation}
		\label{eq:RoI_dep}
		t^*_{\mathrm{RoI}}(\Theta)
		=
		\frac{1}{\cos(\frac{\Theta}{2})+\sin(\frac{\Theta}{2})}.
	\end{equation}
	Unlike the RoI-SR, this quantity is minimized by the MUB pair ($\Theta=\pi/2$).
	Such MUB optimality is also observed for various measures of incompatibility in the absence of state restrictions~\cite{BH2008,DFK2019,ULMH2016}\footnote{In higher dimensions, MUB pairs are not always the most incompatible in terms of depolarizing robustness~\cite{DFK2019}; see also Refs.~\cite{BQGMCC2017,DSFB2019} for related results.}.
	For instance, the commutator norm for qubit rank-one PVMs is maximal for MUB pairs~\cite{MK2022}.
	Fig.~\ref{fig:comparison_dep} compares the ordinary RoI in Eq.~\eqref{eq:RoI_dep} with the RoI-SR in Eq.~\eqref{eq:exact-RoISR-theta}.
	For $t>t_2^*(\Theta)$, two states suffice to detect incompatibility, whereas for $t^*_{\mathrm{RoI}}(\Theta)<t\leq t_2^*(\Theta)$, three states are necessary and sufficient.
	Thus, the gap between the two curves provides a quantitative characterization of the regime in which three states are required to detect incompatibility.
	Remarkably, the RoI-SR is minimized by a non-MUB pair at $\Theta_*=2\arccos(1/\sqrt{3})$.
	Consequently, under two-state restrictions, a non-MUB pair can exhibit stronger noise robustness of incompatibility than a MUB pair.
	This reversal of MUB optimality reveals that the relative strength of measurement incompatibility can depend crucially on the number of available states.
	
	Finally, we show that the non-MUB optimality established above extends to arbitrary pairs of binary qubit measurements, including biased ones.
	To see this, consider a binary qubit measurement $\mathbf A=\{A(+),A(-)\}$ and write
	\begin{equation*}
		A(+)=\lambda_1P+\lambda_2(\mathbb I-P),
	\end{equation*}
	where $P$ is a rank-one projection and $0\leq\lambda_2\leq\lambda_1\leq1$.
	Then $\mathbf A$ is obtained from the PVM $\{P,\mathbb I-P\}$ by classical post-processing with $q(+|+)=\lambda_1$ and $q(+|-)=\lambda_2$.
	Since depolarizing noise is preserved under classical post-processing, the monotonicity of the RoI-SR implies that the two-state threshold cannot decrease under such processing.
	By Theorem~\ref{thm:exact-RoISR-theta}, the threshold is at least $\sqrt3/2$ for any binary rank-one PVM pair, with equality attained by a non-MUB pair.
	Consequently, this non-MUB pair remains most incompatible even among all binary qubit measurement pairs under depolarizing noise.
	For random noise, the same optimality follows from the convexity of $R_2=1/t_2^*-1$ (see Sec.~\ref{subsec:RoI-SR}).
	Indeed, every binary qubit measurement is a convex combination of a rank-one PVM and two deterministic measurements:
	\[
	\mathbf A
	=(\lambda_1-\lambda_2)\{P,\mathbb I-P\}
	+\lambda_2\{\mathbb I,0\}
	+(1-\lambda_1)\{0,\mathbb I\}.
	\]
	Since $R_2$ vanishes for pairs involving a deterministic measurement, Theorem~\ref{thm:exact-RoISR-theta} and the convex decomposition above imply that $R_2\leq 2/\sqrt3-1$ for any binary qubit measurement pair, with equality attained by a non-MUB pair.

	%--------------------------------------------------
	\subsection{Noise robustness on individual line segments}
	\label{subsec:individual-segments}
	In Subsec.~\ref{subsec:RoI-SR_dep_ran}, we evaluated the two-state RoI-SR under depolarizing noise by requiring compatibility on every line segment.
	From the perspective of detecting incompatibility, this corresponds to the best-case scenario in which the two available states can be chosen freely.
	Here we instead fix the line segment and examine how the noise robustness depends on the choice of states.

	%%%%%%%%%%
	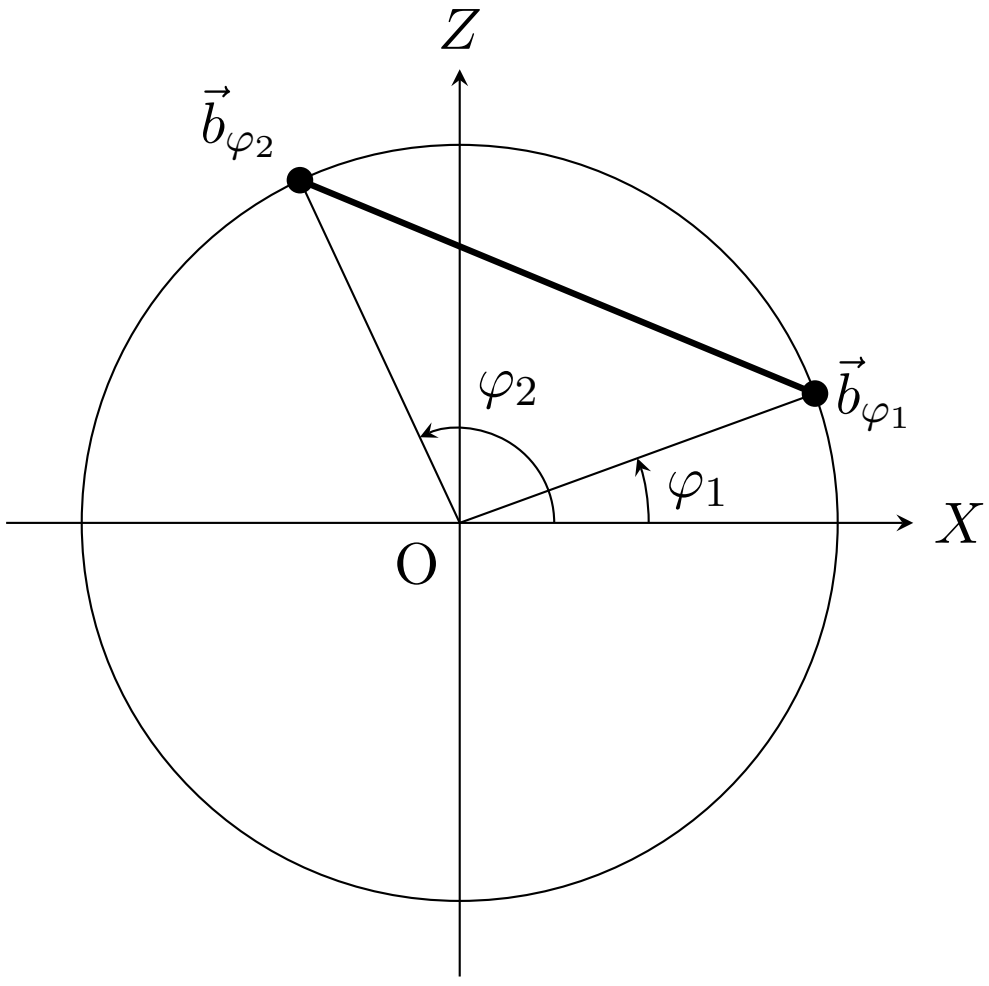
\begin{figure}[h]
		\centering
		\begin{tikzpicture}[scale=2.5] 
			\coordinate (O)  at (0,0);
			\coordinate (P1) at (20:1);  
			\coordinate (P2) at (115:1); 
			
			\draw[->, >=stealth] (-1.2, 0) -- (1.2, 0) node[right] {$X$};
			\draw[->, >=stealth] (0, -1.2) -- (0, 1.2) node[above] {$Z$};
			
			\node[below left] at (O) {O};
			
			\draw (O) circle (1);
			
			\draw (O) -- (P1);
			\draw (O) -- (P2);
			
			\draw[very thick] (P1) -- (P2);
			
			\fill (P1) circle (1pt);
			\fill (P2) circle (1pt);
			\node[right] at (P1) {$\vec b_{\varphi_1}$};
			\node[above left]  at (P2) {$\vec b_{\varphi_2}$};
			
			\draw[->, >=stealth] (0.5, 0) arc (0:20:0.5) node[midway, right] {$\varphi_1$};
			\draw[->, >=stealth] (0.25, 0) arc (0:115:0.25) node[pos=0.8, above right] {$\varphi_2$};
		\end{tikzpicture}
		\caption{Geometric parametrization of a line segment with pure endpoints in the $XZ$ plane $\cS_{\mathrm{XZ}}$. The endpoint states $\rho_{\vp_i}$ are specified by the angles $\vp_i$ ($i=1,2$).}
		\label{fig:segment_param_MUB}
	\end{figure}
\begin{figure}[H]
		\centering
		% 105 deg
		\begin{subfigure}[t]{0.43\linewidth}
			\centering
			\begin{tikzpicture}
				\begin{axis}[
					width=\linewidth,
					height=0.93\linewidth,
					title={$\Theta=105^\circ$},
					xlabel={$\vp_1$ (Degree)},
					ylabel={$\vp_2$ (Degree)},
					xmin=-90, xmax=90,
					ymin=0, ymax=180,
					xtick distance=40,
					ytick distance=40,
					xticklabel={$\pgfmathprintnumber{\tick}^{\circ}$},
					yticklabel={$\pgfmathprintnumber{\tick}^{\circ}$},
					grid=major,
					grid style={dashed, gray!30},
					label style={font=\small},
					tick label style={font=\small},
					title style={font=\small}
					]
					
					\begin{scope}
						\clip
						(0,0) -- (90,90) -- (0,180)
						-- (-90,90) -- cycle;
						
						\addplot[
						color={rgb,255:red,0; green,0; blue,128},
						line width=1.2pt
						] table {pgfplots_data/contour_105.0_1.dat};
						
						\addplot[
						color={rgb,255:red,0; green,0; blue,255},
						line width=1.2pt
						] table {pgfplots_data/contour_105.0_0.98.dat};
						
						\addplot[
						color={rgb,255:red,0; green,128; blue,255},
						line width=1.2pt
						] table {pgfplots_data/contour_105.0_0.96.dat};
						
						\addplot[
						color={rgb,255:red,0; green,255; blue,255},
						line width=1.2pt
						] table {pgfplots_data/contour_105.0_0.94.dat};
						
						\addplot[
						color={rgb,255:red,128; green,255; blue,128},
						line width=1.2pt
						] table {pgfplots_data/contour_105.0_0.92.dat};
						
						\addplot[
						color={rgb,255:red,255; green,128; blue,0},
						line width=1.2pt
						] table {pgfplots_data/contour_105.0_0.88.dat};
						
						\addplot[
						color={rgb,255:red,255; green,0; blue,0},
						line width=1.2pt
						] table {pgfplots_data/contour_105.0_0.875.dat};
						
						\addplot[
						color={rgb,255:red,128; green,0; blue,0},
						line width=1.2pt
						] table {pgfplots_data/contour_105.0_0.8725.dat};
						
						\addplot[
						color={rgb,255:red,128; green,0; blue,0},
						line width=1.2pt
						] table {pgfplots_data/contour_105.0_0.8675.dat};
					\end{scope}
					
					\addplot[
					dashed,
					black,
					line width=1.5pt
					] coordinates {
						(0,0) (90,90) (0,180) (-90,90) (0,0)
					};
					
					\addplot[
					color={rgb,255:red,0; green,51; blue,102},
					line width=1pt
					] coordinates {
						(-90,180) (90,0)
					};
					
					\addplot[
					only marks,
					mark=*,
					mark size=2pt,
					color=black,
					mark options={
						fill=black,
						draw=black,
						line width=0.5pt
					}
					] coordinates {(45,45)};
					
				\end{axis}
			\end{tikzpicture}
		\end{subfigure}
		\hspace{0.015\linewidth}
		% 120 deg
		\begin{subfigure}[t]{0.43\linewidth}
			\centering
			\begin{tikzpicture}
				\begin{axis}[
					width=\linewidth,
					height=0.93\linewidth,
					title={$\Theta=120^\circ$},
					xlabel={$\vp_1$ (Degree)},
					ylabel={$\vp_2$ (Degree)},
					xmin=-90, xmax=90,
					ymin=0, ymax=180,
					xtick distance=40,
					ytick distance=40,
					xticklabel={$\pgfmathprintnumber{\tick}^{\circ}$},
					yticklabel={$\pgfmathprintnumber{\tick}^{\circ}$},
					grid=major,
					grid style={dashed, gray!30},
					label style={font=\small},
					tick label style={font=\small},
					title style={font=\small}
					]
					
					\begin{scope}
						\clip
						(0,0) -- (90,90) -- (0,180)
						-- (-90,90) -- cycle;
						
						\addplot[
						color={rgb,255:red,0; green,0; blue,128},
						line width=1.2pt
						] table {pgfplots_data/contour_120_1.dat};
						
						\addplot[
						color={rgb,255:red,0; green,0; blue,255},
						line width=1.2pt
						] table {pgfplots_data/contour_120_0.98.dat};
						
						\addplot[
						color={rgb,255:red,0; green,128; blue,255},
						line width=1.2pt
						] table {pgfplots_data/contour_120_0.96.dat};
						
						\addplot[
						color={rgb,255:red,0; green,255; blue,255},
						line width=1.2pt
						] table {pgfplots_data/contour_120_0.94.dat};
						
						\addplot[
						color={rgb,255:red,128; green,255; blue,128},
						line width=1.2pt
						] table {pgfplots_data/contour_120_0.92.dat};
						
						\addplot[
						color={rgb,255:red,255; green,255; blue,0},
						line width=1.2pt
						] table {pgfplots_data/contour_120_0.9.dat};
						
						\addplot[
						color={rgb,255:red,255; green,128; blue,0},
						line width=1.2pt
						] table {pgfplots_data/contour_120_0.88.dat};
						
						\addplot[
						color={rgb,255:red,255; green,0; blue,0},
						line width=1.2pt
						] table {pgfplots_data/contour_120_0.875.dat};
						
						\addplot[
						color={rgb,255:red,128; green,0; blue,0},
						line width=1.2pt
						] table {pgfplots_data/contour_120_0.87.dat};
						
						\addplot[
						color={rgb,255:red,128; green,0; blue,0},
						line width=1.2pt
						] table {pgfplots_data/contour_120_0.869.dat};
					\end{scope}
					
					\addplot[
					dashed,
					black,
					line width=1.5pt
					] coordinates {
						(0,0) (90,90) (0,180) (-90,90) (0,0)
					};
					
					\addplot[
					color={rgb,255:red,0; green,51; blue,102},
					line width=1pt
					] coordinates {
						(-90,180) (90,0)
					};
					
					\addplot[
					only marks,
					mark=*,
					mark size=2pt,
					color=black,
					mark options={
						fill=black,
						draw=black,
						line width=0.5pt
					}
					] coordinates {(45,45)};
					
				\end{axis}
			\end{tikzpicture}
		\end{subfigure}
		\vspace{-2mm}
		\par\medskip
		% 135 deg
		\begin{subfigure}[t]{0.43\linewidth}
			\centering
			\begin{tikzpicture}
				\begin{axis}[
					width=\linewidth,
					height=0.93\linewidth,
					title={$\Theta=135^\circ$},
					xlabel={$\vp_1$ (Degree)},
					ylabel={$\vp_2$ (Degree)},
					xmin=-90, xmax=90,
					ymin=0, ymax=180,
					xtick distance=40,
					ytick distance=40,
					xticklabel={$\pgfmathprintnumber{\tick}^{\circ}$},
					yticklabel={$\pgfmathprintnumber{\tick}^{\circ}$},
					grid=major,
					grid style={dashed, gray!30},
					label style={font=\small},
					tick label style={font=\small},
					title style={font=\small}
					]
					
					\begin{scope}
						\clip
						(0,0) -- (90,90) -- (0,180)
						-- (-90,90) -- cycle;
						
						\addplot[
						color={rgb,255:red,0; green,0; blue,128},
						line width=1.2pt
						] table {pgfplots_data/contour_135.0_1.dat};
						
						\addplot[
						color={rgb,255:red,0; green,0; blue,255},
						line width=1.2pt
						] table {pgfplots_data/contour_135.0_0.98.dat};
						
						\addplot[
						color={rgb,255:red,0; green,128; blue,255},
						line width=1.2pt
						] table {pgfplots_data/contour_135.0_0.96.dat};
						
						\addplot[
						color={rgb,255:red,0; green,255; blue,255},
						line width=1.2pt
						] table {pgfplots_data/contour_135.0_0.94.dat};
						
						\addplot[
						color={rgb,255:red,128; green,255; blue,128},
						line width=1.2pt
						] table {pgfplots_data/contour_135.0_0.92.dat};
						
						\addplot[
						color={rgb,255:red,255; green,255; blue,0},
						line width=1.2pt
						] table {pgfplots_data/contour_135.0_0.9.dat};
						
						\addplot[
						color={rgb,255:red,255; green,192; blue,0},
						line width=1.2pt
						] table {pgfplots_data/contour_135.0_0.89.dat};
						
						\addplot[
						color={rgb,255:red,255; green,160; blue,0},
						line width=1.2pt
						] table {pgfplots_data/contour_135.0_0.885.dat};
						
						\addplot[
						color={rgb,255:red,255; green,144; blue,0},
						line width=1.2pt
						] table {pgfplots_data/contour_135.0_0.8825.dat};
						
						\addplot[
						color={rgb,255:red,255; green,141; blue,0},
						line width=1.2pt
						] table {pgfplots_data/contour_135.0_0.882.dat};
					\end{scope}
					
					\addplot[
					dashed,
					black,
					line width=1.5pt
					] coordinates {
						(0,0) (90,90) (0,180) (-90,90) (0,0)
					};
					
					\addplot[
					color={rgb,255:red,0; green,51; blue,102},
					line width=1pt
					] coordinates {
						(-90,180) (90,0)
					};
					
					\addplot[
					only marks,
					mark=*,
					mark size=2pt,
					color=black,
					mark options={
						fill=black,
						draw=black,
						line width=0.5pt
					}
					] coordinates {(45,45)};
					
				\end{axis}
			\end{tikzpicture}
		\end{subfigure}
		\hspace{0.015\linewidth}
		% 150 deg
		\begin{subfigure}[t]{0.43\linewidth}
			\centering
			\begin{tikzpicture}
				\begin{axis}[
					width=\linewidth,
					height=0.93\linewidth,
					title={$\Theta=150^\circ$},
					xlabel={$\vp_1$ (Degree)},
					ylabel={$\vp_2$ (Degree)},
					xmin=-90, xmax=90,
					ymin=0, ymax=180,
					xtick distance=40,
					ytick distance=40,
					xticklabel={$\pgfmathprintnumber{\tick}^{\circ}$},
					yticklabel={$\pgfmathprintnumber{\tick}^{\circ}$},
					grid=major,
					grid style={dashed, gray!30},
					label style={font=\small},
					tick label style={font=\small},
					title style={font=\small}
					]
					
					\begin{scope}
						\clip
						(0,0) -- (90,90) -- (0,180)
						-- (-90,90) -- cycle;
						
						\addplot[
						color={rgb,255:red,0; green,0; blue,128},
						line width=1.2pt
						] table {pgfplots_data/contour_150_1.dat};
						
						\addplot[
						color={rgb,255:red,0; green,0; blue,255},
						line width=1.2pt
						] table {pgfplots_data/contour_150_0.98.dat};
						
						\addplot[
						color={rgb,255:red,0; green,128; blue,255},
						line width=1.2pt
						] table {pgfplots_data/contour_150_0.96.dat};
						
						\addplot[
						color={rgb,255:red,0; green,255; blue,255},
						line width=1.2pt
						] table {pgfplots_data/contour_150_0.94.dat};
						
						\addplot[
						color={rgb,255:red,128; green,255; blue,128},
						line width=1.2pt
						] table {pgfplots_data/contour_150_0.92.dat};
						
						\addplot[
						color={rgb,255:red,160; green,255; blue,96},
						line width=1.2pt
						] table {pgfplots_data/contour_150_0.915.dat};
						
						\addplot[
						color={rgb,255:red,179; green,255; blue,77},
						line width=1.2pt
						] table {pgfplots_data/contour_150_0.912.dat};
						
						\addplot[
						color={rgb,255:red,192; green,255; blue,64},
						line width=1.2pt
						] table {pgfplots_data/contour_150_0.91.dat};
						
						\addplot[
						color={rgb,255:red,211; green,255; blue,45},
						line width=1.2pt
						] table {pgfplots_data/contour_150_0.907.dat};
						
						\addplot[
						color={rgb,255:red,214; green,255; blue,42},
						line width=1.2pt
						] table {pgfplots_data/contour_150_0.9065.dat};
					\end{scope}
					
					\addplot[
					dashed,
					black,
					line width=1.5pt
					] coordinates {
						(0,0) (90,90) (0,180) (-90,90) (0,0)
					};
					
					\addplot[
					color={rgb,255:red,0; green,51; blue,102},
					line width=1pt
					] coordinates {
						(-90,180) (90,0)
					};
					
					\addplot[
					only marks,
					mark=*,
					mark size=2pt,
					color=black,
					mark options={
						fill=black,
						draw=black,
						line width=0.5pt
					}
					] coordinates {(45,45)};
					
				\end{axis}
			\end{tikzpicture}
		\end{subfigure}
		\vspace{-1mm}
		% colorbar
		\begin{tikzpicture}
			\begin{axis}[
				hide axis,
				scale only axis,
				width=0.70\linewidth,
				height=0pt,
				colormap={t_colormap}{
					rgb255(0.000cm)=(128,0,0)
					rgb255(3.725cm)=(128,0,0)
					rgb255(3.750cm)=(255,0,0)
					rgb255(4.000cm)=(255,128,0)
					rgb255(5.000cm)=(255,255,0)
					rgb255(6.000cm)=(128,255,128)
					rgb255(7.000cm)=(0,255,255)
					rgb255(8.000cm)=(0,128,255)
					rgb255(9.000cm)=(0,0,255)
					rgb255(10.000cm)=(0,0,128)
				},
				point meta min=0.8,
				point meta max=1.0,
				colorbar horizontal,
				colorbar style={
					width=0.70\linewidth,
					height=0.12cm,
					xlabel={Noise Parameter $t$},
					xmin=0.8,
					xmax=1.0,
					xtick={0.8,0.85,0.9,0.95,1.0},
					tick label style={font=\scriptsize},
					xlabel style={font=\scriptsize}
				}
				]
				\addplot[draw=none] coordinates {(0,0)};
			\end{axis}
		\end{tikzpicture}
		\vspace{-2mm}
		\caption{Numerically obtained contours of the fixed-segment noise threshold $t^*_2(\Theta;\vp_1,\vp_2)$ for $\Theta=105^\circ,120^\circ,135^\circ$, and $150^\circ$. Each contour corresponds to a fixed threshold $t$ separating the $\cS_0^{\mathrm{line}}$-compatible and $\cS_0^{\mathrm{line}}$-incompatible regimes as $t$ increases. The dashed black boundary encloses the domain used in the numerical search, while the dark-blue solid line denotes the symmetry axis $\vp_1+\vp_2=90^\circ$. Colors closer to red indicate smaller thresholds. As the threshold decreases, the contours approach $(45^\circ,45^\circ)$ along the symmetry axis, corresponding to a limiting family of symmetric, nondegenerate segments whose endpoints approach the bisector direction.}
		\label{fig:nume_non-MUB_dep}
	\end{figure}
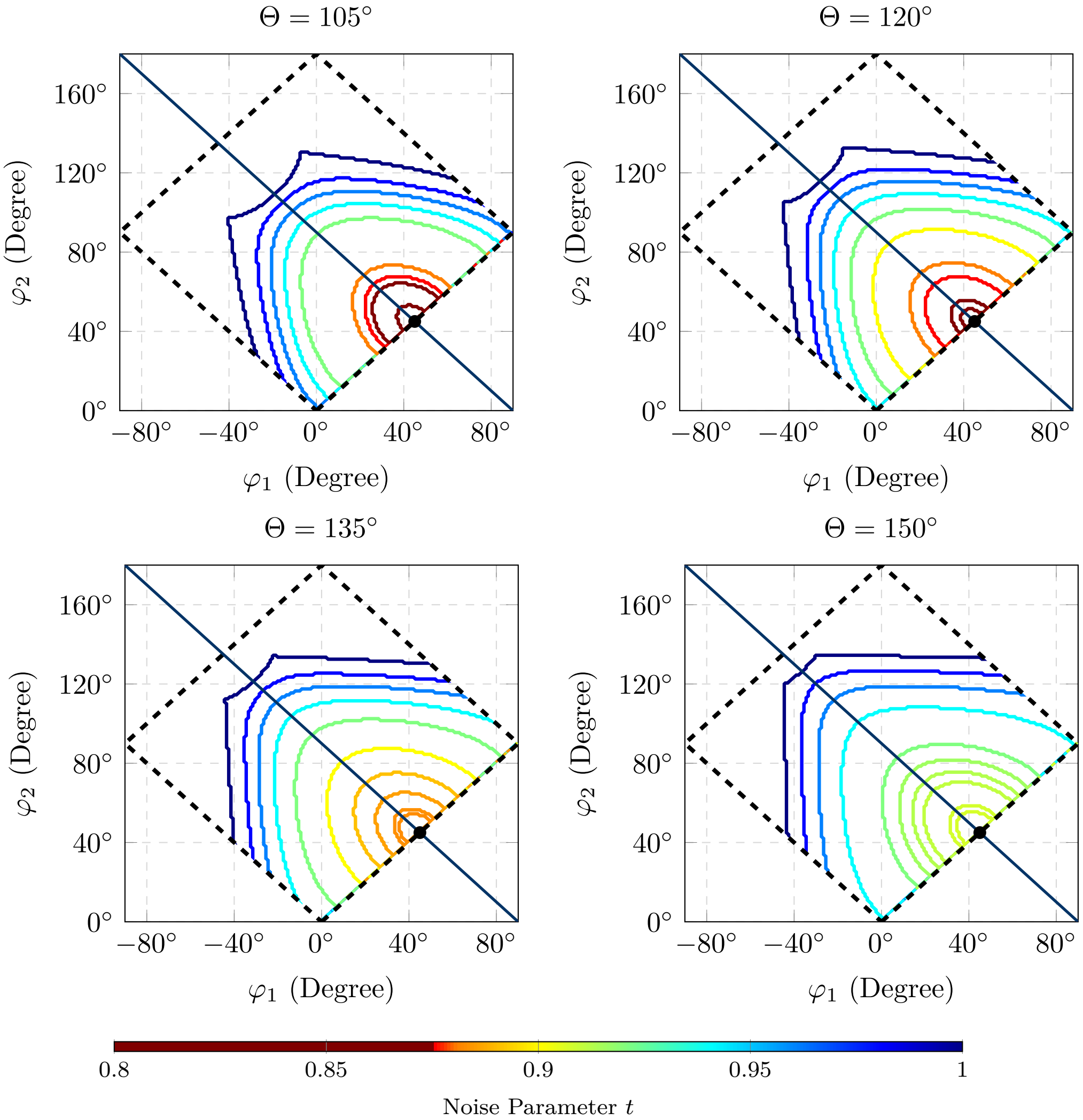

	%%%%%%%%%%
	To identify the line segments on which incompatibility is most robust against noise, it suffices to consider chords of the $XZ$ Bloch disk $\cS_{\mathrm{XZ}}$~\cite{HMT2021} (see also Appendix~\ref{app:line-seg-comp}).
	We parametrize these chords as
	\[
	\cS_0^{\mathrm{line}}(\vp_1,\vp_2)
	\coloneqq 
	\conv\{\rho_{\vp_1},\rho_{\vp_2}\},
	\]
	where
	\[
	\rho_{\vp_i}
	=
	\frac12\left(\mathbb I+\vec b_{\vp_i}\cdot\vec\sigma\right),
	\quad
	\vec b_{\vp_i}
	=
	\cos\vp_i\,\vec x+\sin\vp_i\,\vec z
	\qquad(i=1,2)
	\]
	are the two endpoints.
	The geometric meaning of this parametrization is illustrated in Fig.~\ref{fig:segment_param_MUB}.
	For such segment, we define the noise threshold by
	\begin{equation*}
		t^*_2(\Theta;\vp_1,\vp_2)
		\coloneqq \sup\left\{t\in[0,1]\ \middle|\
		(\Axtb,\Aztb)\text{ is }
		\cS_0^{\mathrm{line}}(\vp_1,\vp_2)\text{-compatible}
		\right\}.
	\end{equation*}
	This quantity characterizes the noise robustness on the segment $\cS_0^{\mathrm{line}}(\vp_1,\vp_2)$.
	Using the following semidefinite program (SDP) for $\cS_0^{\mathrm{line}}$-compatibility~\cite{DFK2019,GQA2019}, we can numerically evaluate this threshold for various line segments by varying $(\vp_1,\vp_2)$:
	\begin{equation*}
		\begin{aligned}
			t_2^*(\Theta;\vp_1,\vp_2)
			=\max_{t\in[0,1],\,\{G(i,j)\}}&\quad t\\
			\text{s.t.}
			&\quad \sum_{j=\pm}\tr[\rho_{\vp_k}G(+,j)]
			=\tr[\rho_{\vp_k}\Axt(+)]
			\quad(k=1,2),\\
			&\quad \sum_{i=\pm}\tr[\rho_{\vp_k}G(i,+)]
			=\tr[\rho_{\vp_k}\Azt(+)]
			\quad(k=1,2),\\
			&\quad \sum_{i,j=\pm}G(i,j)=\mathbb I,\quad
			G(i,j)\geq0\ (\forall i,j=\pm).
		\end{aligned}
	\end{equation*}
	We formulated the SDP using PICOS~\cite{SS2022} and solved it with CVXOPT~\cite{ADV2023}.
	Fig.~\ref{fig:nume_non-MUB_dep} shows the contours of this threshold in the $(\vp_1,\vp_2)$ plane for four representative opening angles $\Theta=105^\circ,120^\circ,135^\circ$, and $150^\circ$.
	For the four angles, the numerical results suggest that the smallest threshold is approached by symmetric line segments whose endpoints converge to the $45^\circ$ direction.
	In Appendix~\ref{app:non_MUB_semi}, we analytically show that this limiting family asymptotically attains the exact RoI-SR in Eq.~\eqref{eq:exact-RoISR-theta}.
	%%%%%%%%%%%%%%%%
	%%%%%%%%%%%%%%%%
	
	%--------------------------------------------------
	\subsection{Other noise models}\label{subsec:other-noise-models}
	In the preceding subsections, we showed that the two-state RoI-SR under depolarizing noise is minimized by a non-MUB pair.
	We now examine whether this non-MUB optimality persists under other standard noise models.

	Following Ref.~\cite{DFK2019}, we consider three classes of noise measurement pairs: probabilistic, jointly measurable, and generalized noise.
	The corresponding noise sets are respectively defined as
	\begin{alignat*}{2}
		&\mathcal{N}^{\mathrm p} &&=
		\bigg\{(\mathbf{M},\mathbf{N}) \mid
		M(i)=p_i\mathbb I,\;
		N(j)=q_j\mathbb I,\;
		p_i,q_j\geq0,\;
		\sum_i p_i=\sum_j q_j=1 \bigg\},
		\\
		&\mathcal{N}^{\mathrm{jm}} &&=
		\left\{(\mathbf{M},\mathbf{N}) \mid
		(\mathbf{M},\mathbf{N})\text{ is compatible}\right\},
		\\
		&\mathcal{N}^{\mathrm g} &&=
		\left\{(\mathbf{M},\mathbf{N}) \mid
		\mathbf{M},\mathbf{N}\text{ are arbitrary POVMs}\right\}.
	\end{alignat*}
	These noise classes satisfy
	\[
	\mathcal{N}^{\mathrm p} \subset \mathcal{N}^{\mathrm{jm}} \subset \mathcal{N}^{\mathrm g}.
	\]
	We continue to consider the binary rank-one PVM pair $(\Axxtb,\Azztb)$ in Eq.~\eqref{eq:noisy-nonMUB-exact0} with opening angle $\Theta\in[\pi/2,\pi)$.
	For a fixed noise pair $(\mathbf{M},\mathbf{N})\in\mathcal{N}^{\mathrm{k}}~(\mathrm{k}\in\{\mathrm{p},\mathrm{jm},\mathrm{g}\})$, we write
	\[
	A^{\vec{m}_{\theta}}_{t,\mathbf{M}}(\pm)
	\coloneqq
	tA^{\vec{m}_{\theta}}(\pm)+(1-t)M(\pm),
	\quad
	A^{\vec{n}_{\theta}}_{t,\mathbf{N}}(\pm)
	\coloneqq
	tA^{\vec{n}_{\theta}}(\pm)+(1-t)N(\pm).
	\]
	By Definition~\ref{def:RoI}, the two-state RoI-SR for each noise model is 
	\begin{equation*}
		t_2^{\mathrm{k}}(\Theta)
		\coloneqq
		\sup \left\{ t\in[0,1] \;\middle|\;
		\begin{array}{l}
			\exists(\mathbf{M},\mathbf{N})\in\mathcal{N}^{\mathrm{k}}\text{ s.t. }\\
			(\mathbf{A}^{\vec{m}_{\theta}}_{t,\mathbf{M}},
			\mathbf{A}^{\vec{n}_{\theta}}_{t,\mathbf{N}})
			\text{ is $\cS_0^{\mathrm{line}}$-compatible for every }
			\cS_0^{\mathrm{line}}
		\end{array}
		\right\}.
	\end{equation*}
	The above inclusions imply
	\[
	t_2^{\mathrm p}(\Theta)
	\leq
	t_2^{\mathrm{jm}}(\Theta)
	\leq
	t_2^{\mathrm g}(\Theta).
	\]
	The derivations of the following results are presented in
	Appendix~\ref{app:other-noise-proofs}.
	
	%--------------------------------------------------
	\paragraph{Probabilistic noise.}
	For probabilistic noise, the uniform trivial noise pair
	\[
	\mathbf{M} = \mathbf{N} = \mathbf{T}
	=
	\left\{ \frac{\mathbb{I}}{2}, \frac{\mathbb{I}}{2} \right\}
	\]
	is optimal.
	Hence the RoI-SR coincides with that obtained for depolarizing noise in Theorem~\ref{thm:exact-RoISR-theta}:
	\[
	t_2^{\mathrm p}(\Theta)
	=
	t^*_2(\Theta).
	\]
	In particular,
	\[
	\min_{\Theta\in[\pi/2,\pi)}
	t_2^{\mathrm p}(\Theta)
	=
	\frac{\sqrt{3}}{2} \simeq 0.866
	\quad
	\left(
	\text{attained at }
	\Theta=2\arccos\frac{1}{\sqrt{3}}
	\simeq109.471^\circ
	\right).
	\]
	
	%--------------------------------------------------
	\paragraph{Jointly measurable noise.}
	For jointly measurable noise, we obtain
	\[
	t_2^{\mathrm{jm}}(\Theta)=
	\begin{cases}
		\displaystyle
		\frac{\sqrt{5}}
		{1+\cos\frac{\Theta}{2}+\sin\frac{\Theta}{2}},\ 
		&
		\displaystyle
		\frac{\pi}{2}\leq\Theta\leq\Theta^{\mathrm{jm}}_0,
		\\[8mm]
		\displaystyle
		\frac{2\left(1+\sin\frac{\Theta}{2}\right)-\cos\frac{\Theta}{2}}
		{\left(1+\sin\frac{\Theta}{2}\right)^2},\ 
		&
		\displaystyle
		\Theta^{\mathrm{jm}}_0 < \Theta<\pi,
	\end{cases}
	\]
	where
	\[
	\Theta^{\mathrm{jm}}_0
	=
	2\arccos\left(\frac{2}{3}\right)
	\simeq 96.38^\circ.
	\]
	Its minimum is
	\[
	\min_{\Theta\in[\pi/2,\pi)}
	t_2^{\mathrm{jm}}(\Theta)
	=
	\frac{25}{27}
	\simeq 0.92593
	\quad
	\left(
	\text{attained at }
	\Theta=2\arccos\frac{3}{5}
	\simeq106.26^\circ
	\right).
	\]
	For comparison, the MUB pair gives
	\[
	t_2^{\mathrm{jm}}
	\left(\frac{\pi}{2}\right)
	=
	\sqrt{10}-\sqrt{5}
	\simeq 0.92621,
	\]
	which is strictly larger than the minimum.
	
	%--------------------------------------------------
	\paragraph{Generalized noise.}
	For generalized noise, we obtain
	\[
	t_2^{\mathrm g}(\Theta)=
	\begin{cases}
		\displaystyle
		\frac{\sqrt{5}-2}
		{2-(\sqrt{5}-1)
			\left(\cos\frac{\Theta}{2}+\sin\frac{\Theta}{2}\right)},\ 
		&
		\displaystyle
		\frac{\pi}{2}\leq\Theta\leq\Theta^{\mathrm{g}}_0,
		\\[8mm]
		\displaystyle
		\frac{\nu_\Theta^2(1-\nu_\Theta^2)}
		{2\left[
			1-\cos\frac{\Theta}{2}
			-\nu_\Theta\sin\frac{\Theta}{2}
			+\nu_\Theta^2\cos\frac{\Theta}{2}
			\right]},\ 
		&
		\displaystyle
		\Theta^{\mathrm{g}}_0<\Theta<\pi,
	\end{cases}
	\]
	where
	\[
	\Theta^{\mathrm{g}}_0
	=
	4\arctan\left(
	\frac{2-\sqrt{5}+\sqrt{7-2\sqrt{5}}}{1+\sqrt{5}}
	\right)
	\simeq 90.81^\circ,
	\]
	and $\nu_\Theta$ is the unique solution in $((\sqrt{5}-1)/2,1)$ of
	\[
	2\cos\frac{\Theta}{2}\,\nu_\Theta^4
	-3\sin\frac{\Theta}{2}\,\nu_\Theta^3
	+4\left(1-\cos\frac{\Theta}{2}\right)\nu_\Theta^2
	+\sin\frac{\Theta}{2}\,\nu_\Theta
	-2\left(1-\cos\frac{\Theta}{2}\right)
	=0.
	\]
	The minimum is
	\[
	\min_{\Theta\in[\pi/2,\pi)}
	t_2^{\mathrm g}(\Theta)
	=
	\frac{2+\sqrt{3}}{4}
	\simeq 0.93301
	\quad
	\left(
	\text{attained at }
	\Theta=2\arccos\frac{1}{\sqrt{3}}
	\simeq109.471^\circ
	\right).
	\]
	For the MUB pair,
	\[
	t_2^{\mathrm g}
	\left(\frac{\pi}{2}\right)
	=
	\frac{\sqrt{5}-2}
	{2-\sqrt{2}(\sqrt{5}-1)}
	\simeq 0.93702,
	\]
	which is again strictly larger than the minimum.

	%%%%%%%%%%%%%%%%%%%%%%%%%%%%%%%%%%
	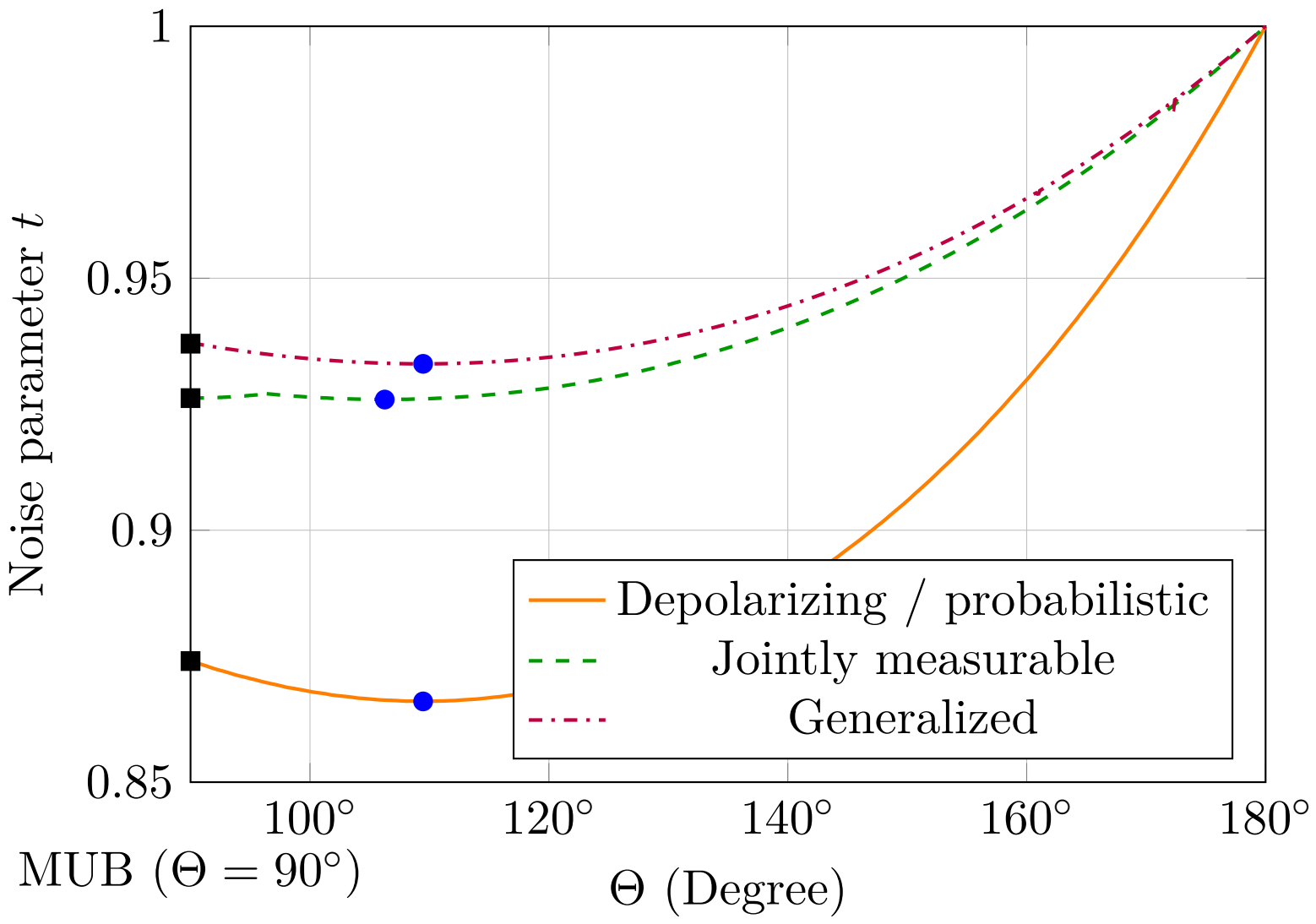
\begin{figure}[H]
		\centering
		\pgfplotstableread[
		col sep=comma,
		ignore chars={"}
		]{generalized_noise.csv}\generalizeddata
		
		\begin{tikzpicture}
			\begin{axis}[
				width=10cm,
				height=7.5cm,
				xlabel={$\Theta$ (Degree)},
				ylabel={Noise parameter $t$},
				xmin=90, xmax=180,
				ymin=0.85, ymax=1.00,
				grid=both,
				major grid style={line width=.2pt,draw=gray!50},
				tick label style={font=\normalsize},
				label style={font=\normalsize},
				legend pos=south east,
				clip=false,
				xticklabel={$\pgfmathprintnumber[fixed,precision=0]{\tick}^\circ$},
				]
				
				% Depolarizing / probabilistic noise
				\addplot[
				domain=90:180,
				samples=200,
				thick,
				color=orange,
				]
				{(-cos(x/2)+sqrt(1+3*pow(sin(x/2),2)))/(2*pow(sin(x/2),2))};
				\addlegendentry{Depolarizing / probabilistic}
				
				% Jointly measurable noise: first branch
				\addplot[
				domain=90:96.379,
				samples=100,
				thick,
				dashed,
				color=green!60!black,
				forget plot,
				]
				{sqrt(5)/(1+cos(x/2)+sin(x/2))};
				
				% Jointly measurable noise: second branch
				\addplot[
				domain=96.379:180,
				samples=150,
				thick,
				dashed,
				color=green!60!black,
				]
				{(2*(1+sin(x/2))-cos(x/2))/pow(1+sin(x/2),2)};
				\addlegendentry{Jointly measurable}
				
				% Generalized noise
				\addplot[
				thick,
				dashdotted,
				color=purple,
				] table[
				x index=0,
				y index=1
				] {\generalizeddata};
				\addlegendentry{Generalized}
				
				% MUB points
				\addplot[
				only marks,
				mark=square*,
				mark size=2pt,
				color=black
				]
				coordinates {(90,0.874032)};
				
				\addplot[
				only marks,
				mark=square*,
				mark size=2pt,
				color=black
				]
				coordinates {(90,0.926210)};
				
				\addplot[
				only marks,
				mark=square*,
				mark size=2pt,
				color=black
				]
				coordinates {(90,0.937016)};
				
				% Non-MUB minima
				\addplot[
				only marks,
				mark=*,
				mark size=2pt,
				color=blue
				]
				coordinates {(109.471,0.866025)};
				
				\addplot[
				only marks,
				mark=*,
				mark size=2pt,
				color=blue
				]
				coordinates {(106.260,0.925926)};
				
				\addplot[
				only marks,
				mark=*,
				mark size=2pt,
				color=blue
				]
				coordinates {(109.471,0.933013)};
				
				\node[
				below=11pt,
				font=\normalsize
				] at (axis cs:90,0.85)
				{MUB $(\Theta=90^\circ)$};
				
			\end{axis}
		\end{tikzpicture}
		
		\caption{
			Comparison of the two-state RoI-SR for the depolarizing (equivalently, probabilistic), jointly measurable, and generalized noise models.
			In all three cases, the minimum RoI-SR is attained at a non-MUB pair (the blue point), showing that the most incompatible pair is non-MUB rather than MUB.
		}
		\label{fig:other_noise_models}
	\end{figure}
	%%%%%%%%%%%%%%%%%%%%%%%%%%%%%%%%%%
	The results for the three noise models are summarized in Fig.~\ref{fig:other_noise_models}.
	Together with Theorem~\ref{thm:exact-RoISR-theta}, these results establish non-MUB optimality for the two-state RoI-SR across all the noise models considered, while MUB pairs remain optimal for the ordinary RoI~\cite{DFK2019}.
	This suggests that the reversal of MUB optimality is a characteristic feature of measurement incompatibility under two-state restrictions, rather than a consequence of a particular noise model.
	The same argument as in Subsec.~\ref{subsec:RoI-SR_dep_ran} applies to the three noise models considered here, since their admissible noise sets are preserved under classical post-processing.
	Thus, for each noise model considered in this paper, a non-MUB pair is among the most incompatible pairs of binary qubit measurements in terms of the two-state RoI-SR.

	%--------------------------------------------------
	%--------------------------------------------------
	\section{Conclusion}\label{sec:conclusion}
	In this work, we introduced the RoI-SR to quantify the noise tolerance of measurement incompatibility detectable using a fixed number of suitably chosen states.
	We derived a necessary and sufficient condition for arbitrary pairs of unbiased binary qubit measurements to be compatible on every line segment of the Bloch ball.
	Our criterion can be viewed as a state-restricted counterpart to Busch's criterion~\cite{B1986} and completely characterizes when incompatibility can be detected using only two states.
	Applying this criterion, we determined the exact two-state RoI-SR for binary rank-one PVM pairs under depolarizing noise for arbitrary opening angles.
	In particular, for the MUB pair $(Z,X)$, we identified the noise threshold left undetermined in Ref.~\cite{HMT2021}, separating the two- and three-state detection regimes.
	Our results thus provide a quantitative characterization of the hierarchy of measurement incompatibility induced by state restrictions.
	A notable finding is that, unlike in the conventional entire-state-space setting, the most incompatible pair under two-state restrictions is a non-MUB pair.
	We also examined the noise robustness on individual line segments numerically using SDP.
	The numerical results suggest a limiting family of symmetric line segments, which we analytically confirmed to asymptotically attain the exact RoI-SR.
	Furthermore, extending our analysis to probabilistic, jointly measurable, and generalized noise models, we found that a non-MUB pair remains the most incompatible in each case.
	This indicates that the reversal of MUB optimality is not specific to depolarizing noise, but persists across the noise models considered.

	From an operational viewpoint, these findings highlight the possibility that the usefulness of measurement incompatibility depends on the available state set.
	An important future direction is to develop quantum information processing tasks in which non-MUB measurements outperform MUB measurements under state restrictions.
	Another direction is to extend the present analysis to higher-dimensional quantum systems.
	In contrast to the qubit case, obtaining an exact characterization under state restrictions is expected to be more difficult in higher-dimensional systems.
	Beyond quantum theory, the RoI-SR framework also extends naturally to general probabilistic theories (GPTs)~\cite{L2017,T2022,P2023,W2025}.
	However, even in polygon models~\cite{JGBB2011,T2024}, one of the simplest classes of GPTs, the geometric structure of the state restrictions determining RoI-SR remains unclear.
	Understanding this structure may provide further insight into how the geometry of the state space influences the hierarchy of measurement incompatibility.

	\acknowledgments{
		The authors thank Teiko Heinosaari and Takayuki Miyadera for fruitful discussions.
		T.S. was supported by JST SPRING Grant No. JPMJSP2168.
		R.T. acknowledges support from JST COI-NEXT program Grant No. JPMJPF2014, and JSPS KAKENHI Grant No. JP25K17314.
		G.K. was supported by JSPS KAKENHI Grant No. 24K06873.
		}

	%--------------------------------------------------
	\section*{Author contributions}
	All authors contributed to the writing and revision of this paper.
	In particular, T.S., R.T., and G.K. were primarily responsible for preparing the paper. 
	G.K. and R.T. developed and proved Theorem 1.
	K.N. and K.Y. performed the numerical calculations.
	T.S. derived the threshold for the symmetric segment and analyzed the other noise models. 
	ChatGPT (OpenAI) was used to assist with English grammar and spelling checks, proofreading, and suggestions for improving wording, clarity, and consistency. 
	The approaches to deriving Theorem 1 and analyzing the other noise models were developed by the authors, while ChatGPT was used to assist with intermediate mathematical calculations. 
	All AI-assisted revisions were reviewed by the authors. 
	The authors remain fully responsible for the mathematical derivations, scientific conclusions, and final content of the paper.
	%--------------------------------------------------
	\bibliographystyle{quantum}
	\bibliography{ref_2}
	%--------------------------------------------------
	%--------------------------------------------------
	\appendix
	%--------------------------------------------------
	%-------------------------------------------------
	
	%--------------------------------------------------
	\section{Proofs of the line-segment compatibility criteria}
	\label{app:line-seg-comp}
	
	In this appendix, we prove Theorem~\ref{thm:general-line-compatibility}, which characterizes line-segment compatibility.
	We first establish two lemmas.
	\begin{lem}\label{lem:completion}
		Let $\alpha,\beta,\alpha',\beta'\in\R$.
		The following conditions are equivalent.
		\begin{enumerate}
			\item[(i)] There exist $u,v\in\R$ and a four-outcome qubit POVM $\{H_{ij}\}_{i,j=\pm1}$ with real symmetric effects satisfying
			\begin{equation}
				\sum_{i,j=\pm1}iH_{ij}
				=\begin{pmatrix}\alpha&\alpha'\\\alpha'&u\end{pmatrix},
				\quad
				\sum_{i,j=\pm1}jH_{ij}
				=\begin{pmatrix}\beta&\beta'\\\beta'&v\end{pmatrix}.
				\label{eq:local-matrices}
			\end{equation}
			\item[(ii)] There exists $c\in\R$ satisfying
			\begin{equation}
				-1+|\alpha+\beta|\le c\le1-|\alpha-\beta|
				\label{eq:frechet}
			\end{equation}
			and
			\begin{equation}
				\begin{pmatrix}
					1-\alpha^2-(\alpha')^2&c-\alpha\beta-\alpha'\beta'\\
					c-\alpha\beta-\alpha'\beta'&1-\beta^2-(\beta')^2
				\end{pmatrix}\geq 0.
				\label{eq:completion-psd}
			\end{equation}
		\end{enumerate}
	\end{lem}
	
	\begin{proof}
		Throughout this proof, ${}^{\mathsf T}$ denotes the transpose of a real vector or matrix.
		For a parameter $c\in\R$, define
		\[
		C=
		\begin{pmatrix}
			1-\alpha^2&c-\alpha\beta\\
			c-\alpha\beta&1-\beta^2
		\end{pmatrix},
		\quad
		\bm d=\begin{pmatrix}\alpha'\\\beta'\end{pmatrix},
		\]
		so that Eq.~\eqref{eq:completion-psd} equals $C-\bm d\bm d^{\mathsf T}\geq0$.
		We also define
		\[
		p_{ij}:=\frac{1+i\alpha+j\beta+ijc}{4},
		\quad
		\bm r_{ij}:=\begin{pmatrix}i-\alpha\\j-\beta\end{pmatrix}.
		\]
		Then $p_{ij}\geq0$ for all $i,j=\pm1$ if and only if Eq.~\eqref{eq:frechet} holds.
		By construction, we have
		\begin{equation}
			\label{eq:lem}
			\sum_{i,j}p_{ij}=1,
			\quad
			\sum_{i,j}p_{ij}\bm r_{ij}=\bm 0,
			\quad
			\sum_{i,j}p_{ij}\bm r_{ij}\bm r_{ij}^{\mathsf T}=C.
		\end{equation}
		Note that when Eq.~\eqref{eq:frechet} holds, $(p_{ij})$ defines a joint probability distribution with marginal means $\alpha,\beta$, where $\bm r_{ij}$ are the centered outcome vectors and $C$ is the covariance matrix.

		(i)$\Rightarrow$(ii):
		Suppose that the POVM $\{H_{ij}\}_{i,j=\pm1}$ satisfying Eq.~\eqref{eq:local-matrices} exists, and write
		\[
		H_{ij}=
		\begin{pmatrix}
			\widetilde p_{ij}&z_{ij}\\
			z_{ij}&q_{ij}
		\end{pmatrix}.
		\]
		The normalization of the POVM and Eq.~\eqref{eq:local-matrices} imply
		\[
		\sum_{i,j}\widetilde p_{ij}=\sum_{i,j}q_{ij}=1,
		\quad
		\sum_{i,j}z_{ij}=0,
		\]
		and
		\[
		\sum_{i,j}i\widetilde p_{ij}=\alpha,
		\quad
		\sum_{i,j}j\widetilde p_{ij}=\beta,
		\quad
		\sum_{i,j}iz_{ij}=\alpha',
		\quad
		\sum_{i,j}jz_{ij}=\beta'.
		\]
		In particular, $\sum_{i,j}z_{ij}\bm r_{ij}=\bm d$.
		Setting $c:=\sum_{i,j}ij\,\widetilde p_{ij}$ and solving the resulting linear equations for $\widetilde p_{ij}$, we obtain
		\[
		\widetilde p_{ij}=\frac{1+i\alpha+j\beta+ijc}{4}=p_{ij}.
		\]
		The positivity of $H_{ij}$ implies $p_{ij}\geq0$ for all $i,j$, which yields Eq.~\eqref{eq:frechet}.
		Next, define
		\[
		L_{ij}:=\begin{pmatrix}\bm r_{ij}&-\bm d\end{pmatrix}.
		\]
		Using Eq.~\eqref{eq:lem}, $\sum_{i,j}q_{ij}=1$, and $\sum_{i,j}z_{ij}\bm r_{ij}=\bm d$, we obtain
		\begin{align*}
			\sum_{i,j}L_{ij}H_{ij}L_{ij}^{\mathsf T}
			&=\sum_{i,j}\bigl[
			p_{ij}\bm r_{ij}\bm r_{ij}^{\mathsf T}
			-z_{ij}(\bm r_{ij}\bm d^{\mathsf T}+\bm d\bm r_{ij}^{\mathsf T})
			+q_{ij}\bm d\bm d^{\mathsf T}
			\bigr]\\
			&=C-\bm d\bm d^{\mathsf T}.
		\end{align*}
		Since $H_{ij}\ge0$, we have $C-\bm d\bm d^{\mathsf T}\geq0$, which is precisely Eq.~\eqref{eq:completion-psd}.

		(ii)$\Rightarrow$(i):
		Suppose that $c$ satisfies Eqs.~\eqref{eq:frechet} and \eqref{eq:completion-psd}.
		Since $C\geq\bm d\bm d^{\mathsf T}\geq0$, we have $\mathrm{Ran}(\bm d\bm d^{\mathsf T})\subseteq\mathrm{Ran}(C)$.
		Also, $\mathrm{Ran}(\bm d\bm d^{\mathsf T})=\mathrm{span}\{\bm d\}$ implies $\bm d\in\mathrm{Ran}(C)$.
		Thus, there exists $\bm w\in\R^2$ such that $C\bm w=\bm d$.
		Setting $m:=\bm w^{\mathsf T}C\bm w$, we obtain
		\[
		0\leq\bm w^{\mathsf T}(C-\bm d\bm d^{\mathsf T})\bm w
		=m-m^2,
		\]
		so that  $0\leq m\leq1$.
		Now set $\ell_{ij}:=\bm w^{\mathsf T}\bm r_{ij}$ and define
		\[
		H_{ij}:=
		p_{ij}
		\begin{pmatrix}
			1&\ell_{ij}\\
			\ell_{ij}&\ell_{ij}^2+1-m
		\end{pmatrix}.
		\]
		Each $H_{ij}$ is positive semidefinite since $p_{ij}\geq0$ and $1-m\geq0$.
		It follows from Eq.~\eqref{eq:lem} that
		\[
		\sum_{i,j}p_{ij}\ell_{ij}=0,
		\quad
		\sum_{i,j}p_{ij}\ell_{ij}^2=m,
		\quad
		\sum_{i,j}p_{ij}\ell_{ij}\bm r_{ij}=C\bm w=\bm d.
		\]
		The first two identities ensure $\sum_{i,j}H_{ij}=\mathbb I$, while the last identity, together with $\sum_{i,j}p_{ij}\bm r_{ij}=0$, ensures Eq.~\eqref{eq:local-matrices} for some $u,v\in\R$.
		This completes the proof.
	\end{proof}
	
	\begin{lem}\label{lem:parallel-chord-compatibility}
		Let $(\mathbf A^{\vec a},\mathbf A^{\vec b})$ be a pair of unbiased binary qubit measurements with Bloch vectors $\vec a$ and $\vec b$ in the $XZ$ plane.
		Fix an orthonormal pair $\vec n,\vec e$ in this plane and write
		\begin{equation}
			\vec a=\alpha\vec n+\alpha'\vec e,
			\quad
			\vec b=\beta\vec n+\beta'\vec e.
			\label{eq:directional-coordinates}
		\end{equation}
		For $F\in(-1,1)$, let $\cS_F$ denote the chord consisting of states with Bloch vectors $F\vec n+s\vec e$, where $|s|\leq\sqrt{1-F^2}$.
		Then the following conditions are equivalent:
		\begin{enumerate}[label=(\roman*),leftmargin=*]
			\item The measurement pair $(\mathbf A^{\vec a},\mathbf A^{\vec b})$ is $\cS_F$-compatible for every $F\in(-1,1)$.
			\item There exists a sequence $(F_k)$ in $(-1,1)$ with $F_k\to1$ such that the pair $(\mathbf A^{\vec a},\mathbf A^{\vec b})$ is $\cS_{F_k}$-compatible for every $k$.
			\item There exist $u,v\in\R$ and a POVM $\{H_{ij}\}_{i,j=\pm1}$ with real symmetric effects satisfying Eq.~\eqref{eq:local-matrices} for the parameters $\alpha,\beta,\alpha',\beta'$ in Eq.~\eqref{eq:directional-coordinates}.
			Here, the matrix representation is taken in the orthonormal basis $\{U\ket{0},U\ket{1}\}$ of $\mc H=\C^2$, where $U$ is a unitary satisfying $U^\dagger(\vec n\cdot\vec\sigma)U=\sigma_z$ and $U^\dagger(\vec e\cdot\vec\sigma)U=\sigma_x$.
			\item The Bloch vectors satisfy
			\begin{equation}
				\begin{aligned}
					|(\vec a+\vec b)\cdot\vec n|&\leq1+\vec a\cdot\vec b+\sqrt{(1-\|\vec a\|^2)(1-\|\vec b\|^2)},\\
					|(\vec a-\vec b)\cdot\vec n|&\leq1-\vec a\cdot\vec b+\sqrt{(1-\|\vec a\|^2)(1-\|\vec b\|^2)}.
				\end{aligned}
				\label{eq:parallel-chord-criterion}
			\end{equation}
		\end{enumerate}
	\end{lem}
	
	\begin{proof}
		Throughout this proof, we work in the orthonormal basis specified in (iii).
		In this basis, the states in $\cS_F$ are represented by
		\begin{equation}
			\rho_{F,s}
			=\frac12(\mathbb I+F\sigma_z+s\sigma_x)
			=\frac12
			\begin{pmatrix}
				1+F&s\\
				s&1-F
			\end{pmatrix},
			\quad
			|s|\leq\sqrt{1-F^2}.
			\label{eq:chord-states}
		\end{equation}
		To characterize $\cS_F$-compatibility, it suffices to consider POVMs with real symmetric effects, since averaging any POVM with its complex conjugate does not change its statistics on $\cS_F$.
		For such a POVM $\{G_{ij}\}_{i,j=\pm1}$, write the difference of the two effects of the first marginal as
		\begin{equation}
			K_A\coloneqq\sum_{i,j=\pm1}iG_{ij}
			=k_0\mathbb I+k_x\sigma_x+k_z\sigma_z.
			\label{eq:KA}
		\end{equation}
		Since the measurements are binary, the first marginal reproduces the statistics of $\mathbf A^{\vec a}$ on $\cS_F$ if and only if
		\[
		\tr[\rho_{F,s}K_A]
		=\tr[\rho_{F,s}(\alpha\sigma_z+\alpha'\sigma_x)]
		=F\alpha+s\alpha'
		\]
		for all $|s|\leq\sqrt{1-F^2}$.
		Since $F\in(-1,1)$, this is equivalent to
		\begin{equation}
			k_x=\alpha',
			\quad
			k_0+Fk_z=F\alpha.
			\label{eq:chord-marginal-condition}
		\end{equation}
		Analogous conditions hold for the second marginal, with $(\alpha,\alpha')$ replaced by $(\beta,\beta')$.
		
		(i)$\Rightarrow$(ii):
		This implication is immediate.
		
		(ii)$\Rightarrow$(iii):
		For each $k$, choose a POVM $\{G_{ij}^{(F_k)}\}$ with real symmetric effects whose marginals reproduce the statistics of $(\mathbf A^{\vec a},\mathbf A^{\vec b})$ on $\cS_{F_k}$.
		Since the set of four-outcome qubit POVMs with real symmetric effects is compact, the sequence of these POVMs has a subsequence converging to a POVM $\{H_{ij}\}$ in this set.
		Let us write
		\[
		\sum_{i,j}iH_{ij}=k_0\mathbb I+k_x\sigma_x+k_z\sigma_z.
		\]
		By the convergence of the POVMs, the corresponding coefficients in Eq.~\eqref{eq:KA} converge to $k_0$, $k_x$, and $k_z$, respectively.
		Taking the limit in Eq.~\eqref{eq:chord-marginal-condition} along the subsequence and using $F_k\to1$, we obtain
		\[
		k_x=\alpha',
		\quad
		k_0+k_z=\alpha.
		\]
		The same argument for the second marginal gives $\beta$ and $\beta'$, proving (iii).
		
		(iii)$\Rightarrow$(i):
		Fix $F\in(-1,1)$.
		Setting $\lambda:=(1+F)/2\in(0,1)$, we define
		\begin{equation}
			G_{ij}^{(F)}:=\lambda H_{ij}+(1-\lambda)\sigma_yH_{-i,-j}\sigma_y
			\label{eq:finite-chord-povm}
		\end{equation}
		so that the resulting $\{G_{ij}^{(F)}\}$ is a POVM with real symmetric effects.
		By Eq.~\eqref{eq:local-matrices}, we have
		\[
		\sum_{i,j}iH_{ij}
		=k_0\mathbb I+\alpha'\sigma_x+k_z\sigma_z,
		\quad
		k_0+k_z=\alpha.
		\]
		Using $\sigma_y\sigma_p\sigma_y=-\sigma_p~(p=x,z)$, we obtain from Eq.~\eqref{eq:finite-chord-povm}
		\begin{align*}
			\sum_{i,j}iG_{ij}^{(F)}
			&=\lambda\sum_{i,j}iH_{ij}-(1-\lambda)\sigma_y\left(\sum_{i,j}iH_{ij}\right)\sigma_y\\
			&=Fk_0\mathbb I+\alpha'\sigma_x+k_z\sigma_z.
		\end{align*}
		Hence Eq.~\eqref{eq:chord-marginal-condition} holds, and the same argument applies to the second marginal.
		Since $F$ is arbitrary, this proves (i).
		
		(iii)$\Leftrightarrow$(iv):
		By Lemma~\ref{lem:completion}, condition (iii) holds if and only if there exists $c\in\R$ satisfying Eqs.~\eqref{eq:frechet} and \eqref{eq:completion-psd}.
		Using
		\[
		\alpha^2+(\alpha')^2=\|\vec a\|^2,
		\quad
		\beta^2+(\beta')^2=\|\vec b\|^2,
		\quad
		\alpha\beta+\alpha'\beta'=\vec a\cdot\vec b,
		\]
		we can rewrite Eq.~\eqref{eq:completion-psd} as
		\[
		\begin{pmatrix}
			1-\|\vec a\|^2&c-\vec a\cdot\vec b\\
			c-\vec a\cdot\vec b&1-\|\vec b\|^2
		\end{pmatrix}\geq0.
		\]
		Since both diagonal entries are nonnegative, the matrix is positive semidefinite if and only if its determinant is nonnegative, i.e.,
		\[
		(c-\vec a\cdot\vec b)^2
		\leq(1-\|\vec a\|^2)(1-\|\vec b\|^2).
		\]
		Setting $\Delta:=\sqrt{(1-\|\vec a\|^2)(1-\|\vec b\|^2)}$, we can rewrite this condition as
		\[
		\vec a\cdot\vec b-\Delta\leq c\leq\vec a\cdot\vec b+\Delta.
		\]
		Hence condition (iii) holds if and only if the two intervals
		\[
		[-1+|\alpha+\beta|,1-|\alpha-\beta|],
		\quad
		[\vec a\cdot\vec b-\Delta,\vec a\cdot\vec b+\Delta]
		\]
		intersect.
		Note that both intervals are nonempty, because $|\alpha+\beta|+|\alpha-\beta|=2\max\{|\alpha|,|\beta|\}\leq2$ and $\Delta\geq0$.
		Their intersection is nonempty if and only if
		\[
		|\alpha+\beta|\leq1+\vec a\cdot\vec b+\Delta,
		\quad
		|\alpha-\beta|\leq1-\vec a\cdot\vec b+\Delta.
		\]
		Using $\alpha\pm\beta=(\vec a\pm\vec b)\cdot\vec n$, we obtain Eq.~\eqref{eq:parallel-chord-criterion}, completing the proof.
	\end{proof}

	\begin{proof}[Proof of Theorem~\ref{thm:general-line-compatibility}]
		Without loss of generality, the Bloch vectors $\vec a$ and $\vec b$ may be assumed to lie in the $XZ$ plane.
		As in Ref.~\cite{HMT2021}, it suffices to consider chords of the Bloch disk $\cS_{\mathrm{XZ}}$.
		In fact, any POVM reproducing the target statistics on the orthogonal projection of a line segment onto $\cS_{\mathrm{XZ}}$ can be made real symmetric by averaging it with its complex conjugate.
		Since the resulting POVM and the target measurements have no $\sigma_y$ components, their statistics also coincide on the original segment.
		By Lemma~\ref{lem:parallel-chord-compatibility}, the pair $(\mathbf A^{\vec a},\mathbf A^{\vec b})$ is compatible on every chord of the Bloch disk if and only if Eq.~\eqref{eq:parallel-chord-criterion} holds for every unit vector $\vec n$ in the $XZ$ plane. 
		Maximizing the left-hand sides of these inequalities over $\vec n$ yields Eq.~\eqref{eq:general-line-criterion}, completing the proof.
	\end{proof}
	
	%--------------------------------------------------
	\section{Proof of Theorem~\ref{thm:exact-RoISR-theta}: RoI-SR and the optimal opening angle}\label{sec:prf_RoI-SR_PVM}
	\begin{proof}
		For the noisy pair in Eq.~\eqref{eq:noisy-nonMUB-exact}, Eq.~\eqref{eq:exact-line-region} reduces to
		\begin{equation}
			t\cos\frac{\Theta}{2}+t^2\sin^2\frac{\Theta}{2}\leq1,
			\quad
			t\sin\frac{\Theta}{2}+t^2\cos^2\frac{\Theta}{2}\leq1.
			\label{eq:noisy-line-criterion}
		\end{equation}
		By Definition~\ref{def:RoI}, the robustness $t^*_2(\Theta)$ is the largest $t\in[0,1]$ for which both inequalities in Eq.~\eqref{eq:noisy-line-criterion} hold.
		Since both left-hand sides are strictly increasing in $t\in[0,1]$, the threshold $t^*_2(\Theta)$ is determined by whichever inequality is saturated first as $t$ increases.
		We calculate the difference between the left-hand sides of the first and second
		inequalities in Eq.~\eqref{eq:noisy-line-criterion} as
		\begin{equation}
			\label{eq:ineq}
			t\left(
			\sin\frac{\Theta}{2}-\cos\frac{\Theta}{2}
			\right)
			\left[
			t\left(
			\sin\frac{\Theta}{2}+\cos\frac{\Theta}{2}
			\right)-1
			\right].
		\end{equation}
		Let $t$ be the value at which the first inequality is saturated.
		Since $t\leq1$, we have
		\[
		1=t\cos\frac{\Theta}{2}+t^2\sin^2\frac{\Theta}{2}
		\leq 
		t\left(
		\cos\frac{\Theta}{2}
		+
		\sin\frac{\Theta}{2}
		\right).
		\]
		It implies, together with $\sin\frac{\Theta}{2}\geq\cos\frac{\Theta}{2}$, that Eq.~\eqref{eq:ineq} is nonnegative at this value of $t$ and thus the second inequality is still satisfied.
		Hence the value of $t$ saturating the first inequality is the value $t^*_2(\Theta)$.
		Taking the positive root of 
		\[
		t\cos\frac{\Theta}{2}
		+
		t^2\sin^2\frac{\Theta}{2}
		=
		1
		\]
		gives
		\[
		t^*_2(\Theta)
		=
		\frac{
			-\cos\left(\frac{\Theta}{2}\right)
			+\sqrt{1+3\sin^2\left(\frac{\Theta}{2}\right)}
		}{
			2\sin^2\left(\frac{\Theta}{2}\right)
		}.
		\]
		An elementary minimization of this expression gives Eqs.~\eqref{eq:exact-global-minimum} and \eqref{eq:exact-optimal-angle}.
	\end{proof}

	%--------------------------------------------------
	\section{RoI-SR from symmetric line segments}
	\label{app:non_MUB_semi}
	In this appendix, we show that the symmetric line segments suggested by Fig.~\ref{fig:nume_non-MUB_dep} asymptotically attain the exact RoI-SR under depolarizing noise.
	For the noisy measurement pair $(\Axtb,\Aztb)$ in Eq.~\eqref{eq:noisy-nonMUB-exact}, consider the symmetric family of line segments
	\begin{equation}
		\cSl(\alpha)
		\coloneqq \conv\!\left\{\rho_{\frac{\pi}{4}+\alpha},
		\rho_{\frac{\pi}{4}-\alpha}\right\},
		\quad 0<\alpha\leq\frac{\pi}{4},
		\label{eq:ansatz-segment}
	\end{equation}
	where $\rho_\varphi$ denotes the pure state with Bloch vector $\cos\varphi\,\vec x+\sin\varphi\,\vec z$.
	As $\alpha\to0^+$, the segment shrinks to the pure state $\rho_{\frac{\pi}{4}}$.
	For each segment in this family, we define
	\begin{equation*}
		t_{\mathrm{sym}}(\Theta;\alpha)
		\coloneqq \sup\!\left\{t\in[0,1]\ \middle|\
		(\Axtb,\Aztb)\text{ is }\cSl(\alpha)\text{-compatible}\right\}.
	\end{equation*}
	To apply Lemma~\ref{lem:parallel-chord-compatibility}, we note that the symmetric segments in Eq.~\eqref{eq:ansatz-segment} are precisely the chords $\cS_F$ with $\vec n=(\vec x+\vec z)/\sqrt2$ and $F=\cos\alpha$.
	For the pair $(\Axtb,\Aztb)$, the Bloch vectors $\vec a=t\vec m_\theta$ and $\vec b=t\vec n_\theta$ satisfy
	\[
	(\vec a+\vec b)\cdot\vec n=2t\cos\frac{\Theta}{2},
	\quad
	(\vec a-\vec b)\cdot\vec n=0,
	\]
	\[
	\vec a\cdot\vec b=t^2\cos\Theta,
	\quad
	\|\vec a\|=\|\vec b\|=t.
	\]
	Thus, Eq.~\eqref{eq:parallel-chord-criterion} reduces to
	\begin{equation}
		t\cos\frac{\Theta}{2}+t^2\sin^2\frac{\Theta}{2}\leq1,
		\label{eq:ansatz-quadratic}
	\end{equation}
	since the other inequality is automatically satisfied.
	As discussed in Appendix~\ref{sec:prf_RoI-SR_PVM}, this condition holds if and only if $t\leq t_2^*(\Theta)$.
	By definition, $t_{\mathrm{sym}}(\Theta;\alpha)\geq t_2^*(\Theta)$ for every $\alpha\in(0,\pi/4]$.
	Now suppose that $\limsup_{\alpha\to0^+}t_{\mathrm{sym}}(\Theta;\alpha)>t_2^*(\Theta)$ and choose $t$ strictly between these two values.
	Then there exists a sequence $\alpha_k\to0^+$ such that $t_{\mathrm{sym}}(\Theta;\alpha_k)>t$ for every $k$.
	Since decreasing $t$ preserves compatibility on each segment, the noisy pair at this fixed $t$ is $\cSl(\alpha_k)$-compatible for every $k$.
	As $\cos\alpha_k\to1$, Lemma~\ref{lem:parallel-chord-compatibility} implies Eq.~\eqref{eq:ansatz-quadratic}, contradicting $t>t_2^*(\Theta)$.
	Consequently,
	\begin{equation*}
		\lim_{\alpha\to0^+}t_{\mathrm{sym}}(\Theta;\alpha)
		=t_2^*(\Theta).
	\end{equation*}
	Note that the limiting segment at $\alpha=0$ consists of a single state, on which any measurement pair is compatible. 
	Thus the fixed-segment noise threshold is discontinuous at this degenerate limit.

	%--------------------------------------------------
	\section{Proofs for the probabilistic, jointly measurable, and generalized noise models}
	\label{app:other-noise-proofs}
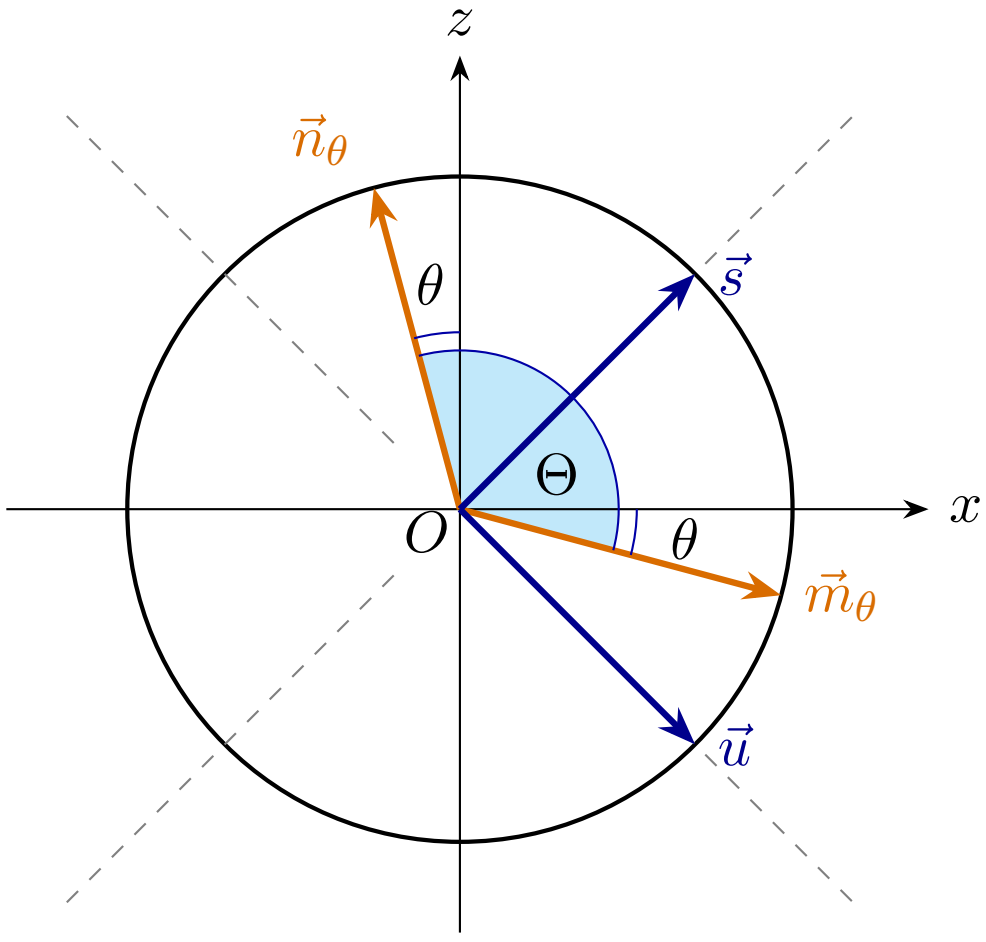
\begin{figure}[h]
		\centering
		\begin{tikzpicture}[
			>=Stealth,
			vec/.style={very thick,-{Stealth[length=2.5mm]}}
			]
			\def\R{2.2}
			
			\fill[cyan!22] (0,0) -- (-15:1.05)
			arc[start angle=-15,end angle=105,radius=1.05] -- cycle;
			
			\draw[thick] (0,0) circle (\R);
			\draw[dashed,gray] (-2.6,-2.6) -- (-0.43,-0.43);
			\draw[dashed,gray] (0.43,0.43) -- (2.6,2.6);
			\draw[dashed,gray] (-2.6,2.6) -- (-0.43,0.43);
			\draw[dashed,gray] (0.43,-0.43) -- (2.6,-2.6);
			
			\draw[->] (-3,0) -- (3.1,0) node[right] {$x$};
			\draw[->] (0,-2.8) -- (0,3) node[above] {$z$};
			
			\draw[vec,orange!85!black] (0,0) -- (105:\R)
			node[above left] {$\vec{n}_{\theta}$};
			\draw[vec,orange!85!black] (0,0) -- (-15:\R)
			node[right] {$\vec{m}_{\theta}$};
			\draw[vec,blue!55!black] (0,0) -- (45:\R)
			node[right] {$\vec s$};
			\draw[vec,blue!55!black] (0,0) -- (-45:\R)
			node[right] {$\vec u$};
			
			\draw[blue!65!black] (90:1.17)
			arc[start angle=90,end angle=105,radius=1.17];
			\draw[blue!65!black] (-15:1.17)
			arc[start angle=-15,end angle=0,radius=1.17];
			\draw[blue!65!black] (-15:1.05)
			arc[start angle=-15,end angle=105,radius=1.05];
			
			\node at (97.5:1.50) {$\theta$};
			\node at (-7.5:1.50) {$\theta$};
			\node at (20:0.68) {$\Theta$};
			
			\node at (-0.22,-0.15) {$O$};
		\end{tikzpicture}
		\caption{Symmetric pair of measurement directions in the $XZ$ plane.}
		\label{fig:SMP3}
	\end{figure}

	In this appendix, we derive the two-state RoI-SR of the binary rank-one PVM pair $(\Axxtb,\Azztb)$ defined in Eq.~\eqref{eq:noisy-nonMUB-exact0}, with opening angle  $\Theta\in[\pi/2,\pi)$, for the three noise models considered in Subsec.~\ref{subsec:other-noise-models}.
	For convenience, we define the orthonormal directions (see Fig.~\ref{fig:SMP3})
	\begin{equation*}
		\vec s
		\coloneqq 
		\frac{\vec x+\vec z}{\sqrt{2}},
		\quad
		\vec u
		\coloneqq 
		\frac{\vec x-\vec z}{\sqrt{2}}.
	\end{equation*}
	In these directions, the original Bloch vectors can be written as
	\[
	\vec m_\theta=\cos\frac{\Theta}{2}\,\vec s+\sin\frac{\Theta}{2}\,\vec u,
	\quad
	\vec n_\theta=\cos\frac{\Theta}{2}\,\vec s-\sin\frac{\Theta}{2}\,\vec u.
	\]
	%%%%%%%%%%%%%
	%%%%%%%%%%%%%

	%--------------------------------------------------
	\subsection{Averaging the noise measurements}
	We first show that the noise measurements can be taken to be unbiased and symmetric.
	For brevity, write $\mathbf A=\Axxtb$ and $\mathbf B=\Azztb$, and use the notation for the noisy measurements introduced in Eq.~\eqref{eq:noisy_meas}.
	Let us fix the noise set $\mathcal{N}^{\mathrm{k}}~(\mathrm{k}\in\{\mathrm{p},\mathrm{jm},\mathrm{g}\})$, and consider two noise pairs $(\mathbf M_\alpha,\mathbf N_\alpha)\in\mathcal{N}^{\mathrm{k}}$ ($\alpha=1,2$) such that the corresponding noisy measurement pairs $(\mathbf A_{t,\mathbf M_\alpha},\mathbf B_{t,\mathbf N_\alpha})$ are compatible on every line segment.
	By the convexity of $\cS_0$-compatibility (see Sec.~\ref{subsec:RoI-SR}), the averaged noise pair
	\[
	\overline{\mathbf M}\coloneqq\frac{\mathbf M_1+\mathbf M_2}{2},
	\quad
	\overline{\mathbf N}\coloneqq\frac{\mathbf N_1+\mathbf N_2}{2}
	\]
	also yields a noisy pair compatible on every line segment at the same $t$.
	Moreover, the averaged noise pair is admissible by convexity of $\mc N^{\mathrm k}$.
	We apply this property to simplify the noise measurements by exploiting symmetries of the original PVM pair.
	Let
	\[
	U\coloneqq \frac{\sigma_x+\sigma_z}{\sqrt2},
	\quad
	V\coloneqq \sigma_y.
	\]
	In each step, we denote the noise pair under consideration by $(\mathbf M_1,\mathbf N_1)\in\mc N^{\mathrm k}$ and define a transformed noise pair $(\mathbf M_2,\mathbf N_2)$ by one of the following transformations:
	\begin{alignat*}{2}
		M_2(i)&=M_1(i)^*,
		&\quad N_2(j)&=N_1(j)^*;
		\notag\\
		M_2(i)&=UN_1(i)U^\dagger,
		&\quad N_2(j)&=UM_1(j)U^\dagger;
		\\
		M_2(i)&=VM_1(-i)V^\dagger,
		&\quad N_2(j)&=VN_1(-j)V^\dagger,
	\end{alignat*}
	where $i,j\in\{+,-\}$ and $*$ denotes complex conjugation in the eigenbasis of $\sigma_z$.
	These transformations preserve the noise set $\mc N^{\mathrm k}$ and leave the original PVM pair $(\Axxtb,\Azztb)$ invariant.
	They also map line segments to line segments.
	For each transformation, a joint POVM $\mathbf G_1$ on the corresponding transformed line segment gives a joint POVM $\mathbf G_2$ through
	\[
	G_2(i,j)=
	\begin{cases}
		G_1(i,j)^*,\\
		UG_1(j,i)U^\dagger,\\
		VG_1(-i,-j)V^\dagger
	\end{cases}
	\]
	respectively.
	Hence the transformed noise pair $(\mathbf M_2,\mathbf N_2)$ satisfies the same compatibility condition as $(\mathbf M_1,\mathbf N_1)$.
	By the averaging property established above, we may therefore average these noise pairs without changing $t$.
	We now apply the three transformations successively.
	First, averaging with the complex-conjugate noise pair removes the $\sigma_y$ components, so the noise measurements can be restricted to the $XZ$ plane.
	Next, conjugation by $U$ exchanges the original PVMs $(\Axxtb,\Azztb)$, fixes $\vec s$, and sends $\vec u$ to $-\vec u$.
	Since $U^2=\mathbb I$, the averaged noise measurements satisfy $U\overline{\mathbf M}U^\dagger=\overline{\mathbf N}$.	
	Consequently, we can assume
	\begin{align*}
		M(+)=\frac12\left[\gamma\mathbb I
		+(\xi\vec s+\eta\vec u)\cdot\vec\sigma\right],\quad
		N(+)=\frac12\left[\gamma\mathbb I
		+(\xi\vec s-\eta\vec u)\cdot\vec\sigma\right],
	\end{align*}
	where $\gamma,\xi,\eta\in\mathbb R$.
	Finally, the third transformation replaces $\gamma$ by $2-\gamma$ while leaving $\xi$ and $\eta$ unchanged.
	Averaging once more allows us to set $\gamma=1$.
	Since each symmetrization preserves admissibility and compatibility on every segment at the same $t$, the noise threshold $t_2^{\mathrm k}(\Theta)$ can be evaluated by restricting to the symmetrized noise pairs.

	Overall, without loss of generality, we can take
	\begin{align}
		M(\pm)=\frac12\left[\mathbb I\pm
		(\xi\vec s+\eta\vec u)\cdot\vec\sigma\right],\quad
		N(\pm)=\frac12\left[\mathbb I\pm
		(\xi\vec s-\eta\vec u)\cdot\vec\sigma\right].
		\label{eq:app-reduced-noise}
	\end{align}
	The resulting noisy pair $(\mathbf A_{t,\mathbf M},\mathbf B_{t,\mathbf N})$ has Bloch vectors
	\[
	\vec a=\mu\vec s+\nu\vec u,
	\quad
	\vec b=\mu\vec s-\nu\vec u,
	\]
	where
	\begin{equation}
		\mu=t\cos\frac{\Theta}{2}+(1-t)\xi,
		\quad
		\nu=t\sin\frac{\Theta}{2}+(1-t)\eta.
		\label{eq:app-mu-nu}
	\end{equation}
	Here $\mu,\nu\in\R$ are not necessarily nonnegative.
	Since $\|\vec a\|=\|\vec b\|$, $\|\vec a+\vec b\|=2|\mu|$, and $\|\vec a-\vec b\|=2|\nu|$, Eq.~\eqref{eq:exact-line-region} implies that the noisy pair is compatible on every line segment if and only if
	\begin{equation}
		|\mu|+\nu^2\leq1,
		\quad
		|\nu|+\mu^2\leq1.
		\label{eq:app-main-condition}
	\end{equation}
	By Eq.~\eqref{eq:app-main-condition}, the threshold for each noise model can be expressed as
	\begin{equation*}
		t_2^{\mathrm k}(\Theta)
		=
		\sup\left\{
		t\in[0,1]
		\ \middle|\
		\begin{aligned}
			&\exists\,(\mathbf M,\mathbf N)\in\mc N^{\mathrm k}
			\text{ of the form \eqref{eq:app-reduced-noise}}\\
			&\text{such that }
			|\mu|+\nu^2\leq1,\quad
			|\nu|+\mu^2\leq1
		\end{aligned}
		\right\},
	\end{equation*}
	where $\mu$ and $\nu$ are given by Eq.~\eqref{eq:app-mu-nu}.

	%--------------------------------------------------
	\subsection{Probabilistic noise}
	
	For probabilistic noise, the reduced form in Eq.~\eqref{eq:app-reduced-noise} necessarily has $\xi=\eta=0$.
	Thus, by the symmetrization above, it is enough to consider the noise pair 
	\[
	\mathbf M=\mathbf N=\mathbf T
	=\left\{\frac{\mathbb I}{2},\frac{\mathbb I}{2}\right\},
	\]
	and the probabilistic-noise RoI-SR coincides with the depolarizing-noise RoI-SR:
	\begin{equation*}
		t_2^{\mathrm p}(\Theta)
		=t^*_2(\Theta).
	\end{equation*}

	%--------------------------------------------------
	\subsection{Generalized noise}
	For generalized noise, Eq.~\eqref{eq:app-reduced-noise} defines valid POVMs if and only if
	\begin{equation*}
		\xi^2+\eta^2\leq1.
	\end{equation*}
	For $t<1$, this is equivalent, by Eq.~\eqref{eq:app-mu-nu}, to
	\begin{equation}	\big(\mu-t\cos\frac{\Theta}{2}\big)^2+\big(\nu-t\sin\frac{\Theta}{2}\big)^2\leq(1-t)^2.
		\label{eq:app-generalized-condition}
	\end{equation}
	By Eq.~\eqref{eq:app-main-condition}, replacing $(\mu,\nu)$ by $(|\mu|,|\nu|)$ preserves compatibility on every line segment.
	Since this replacement does not increase the left-hand side of Eq.~\eqref{eq:app-generalized-condition}, we may assume $\mu,\nu\geq0$.
	If $\mu>\nu$, exchanging them also preserves the conditions in Eq.~\eqref{eq:app-main-condition} and cannot increase the squared distance, because
	\[
	\begin{aligned}
		\big(\mu-t\cos\frac{\Theta}{2}\big)^2+\big(\nu-t\sin\frac{\Theta}{2}\big)^2 -\big(\nu-t\cos\frac{\Theta}{2}&\big)^2-\big(\mu-t\sin\frac{\Theta}{2}\big)^2\\
		&=2t\big(\sin\frac{\Theta}{2}-\cos\frac{\Theta}{2}\big)(\mu-\nu)\geq0.
	\end{aligned}
	\]
	Hence it suffices to consider $0\leq\mu\leq\nu$.
	In this range, Eq.~\eqref{eq:app-main-condition} reduces to $\mu+\nu^2\leq1$.
	Consequently, the generalized-noise threshold can be expressed as
	\begin{equation}
		t_2^{\mathrm g}(\Theta)
		=
		\sup\left\{
		t\in[0,1]
		\ \middle|\
		\begin{aligned}
			&\exists\,0\leq\mu\leq\nu
			\text{ such that}\\
			&\mu+\nu^2\leq1,\\
			&\left(\mu-t\cos\frac{\Theta}{2}\right)^2
			+\left(\nu-t\sin\frac{\Theta}{2}\right)^2
			\leq(1-t)^2
		\end{aligned}
		\right\}.
		\label{eq:app-generalized-optimization}
	\end{equation}

	We next solve this optimization problem and identify the threshold $t_2^{\mathrm g}(\Theta)$, which we will often write simply as $t^*$.
	By compactness of the feasible set in Eq.~\eqref{eq:app-generalized-optimization}, the supremum defining $t^*$ is attained.
	We also note that since the original PVM pair is not compatible on every line segment, the optimal value satisfies $t^*<1$.
	Suppose that an optimal pair $(\mu^*,\nu^*)$ satisfies $\mu^*+{\nu^*}^2<1$.
	Keeping the same noise pair, let
	\[
	t_\delta\coloneqq t^*+\delta(1-t^*),
	\quad 0<\delta<1.
	\]
	By Eq.~\eqref{eq:app-mu-nu}, the corresponding parameters are
	\[
	\mu_\delta=(1-\delta)\mu^*
	+\delta\cos\frac{\Theta}{2},
	\quad
	\nu_\delta=(1-\delta)\nu^*
	+\delta\sin\frac{\Theta}{2}.
	\]
	Since $0\leq\mu^*\leq\nu^*$ and $\cos(\frac{\Theta}{2})\leq\sin(\frac{\Theta}{2})$, we still have $0\leq\mu_\delta\leq\nu_\delta$.
	Moreover, by continuity, $\mu_\delta+\nu_\delta^2<1$ for sufficiently small $\delta>0$.
	Thus the noisy pair remains compatible on every line segment at $t_\delta>t^*$, contradicting optimality.
	Therefore, at an optimum, we must have
	\begin{equation*}
		\mu+\nu^2=1.
	\end{equation*}
	Writing $r\coloneqq \frac{\sqrt5-1}{2}$, we can parametrize the boundary as
	\begin{equation*}
		\mu=1-\nu^2,\quad r\leq\nu\leq1,
	\end{equation*}
	where the lower bound follows from $\mu\leq\nu$.
	Expanding Eq.~\eqref{eq:app-generalized-condition} gives
	\begin{equation}
		t\leq\frac{1-\mu^2-\nu^2}{2(1-\mu \cos\frac{\Theta}{2}-\nu \sin\frac{\Theta}{2})}.
		\label{eq:app-generalized-t-bound}
	\end{equation}
	Note that the denominator is strictly positive.
	By the Cauchy--Schwarz inequality,
	\[
	\mu\cos\frac{\Theta}{2}
	+\nu\sin\frac{\Theta}{2}
	\leq\sqrt{\mu^2+\nu^2}\leq1,
	\]
	and the equality would require
	$(\mu,\nu)=(\cos\frac{\Theta}{2},\sin\frac{\Theta}{2})$,
	which violates the inequalities in Eq.~\eqref{eq:app-main-condition}.
	Substituting $\mu=1-\nu^2$ in Eq.~\eqref{eq:app-generalized-t-bound}, we obtain
	\begin{equation*}
		t\leq \frac{\nu^2(1-\nu^2)}{2(1-\cos\frac{\Theta}{2}+\cos\frac{\Theta}{2}\nu^2-\sin\frac{\Theta}{2}\nu)}=:T_\Theta(\nu),
	\end{equation*}
	that is, 
	\begin{equation*}
		t_2^{\mathrm g}(\Theta)
		\leq \max_{r\leq\nu\leq1}T_\Theta(\nu).
	\end{equation*}
	To show that this bound is tight, fix any $\nu\in[r,1]$ and set $\mu=1-\nu^2$.
	Taking $t=T_\Theta(\nu)$ and solving Eq.~\eqref{eq:app-mu-nu} for the noise parameters, we obtain
	\[
	\xi=\frac{\mu-t\cos\frac{\Theta}{2}}{1-t},
	\quad
	\eta=\frac{\nu-t\sin\frac{\Theta}{2}}{1-t}.
	\]
	Here $0\leq t<1$; in fact, the denominator minus the numerator in Eq.~\eqref{eq:app-generalized-t-bound} equals $(\mu-\cos\frac{\Theta}{2})^2+(\nu-\sin\frac{\Theta}{2})^2>0$.
	Thus, Eq.~\eqref{eq:app-generalized-condition} is saturated.
	In particular, $\xi^2+\eta^2=1$ holds, and every value $T_\Theta(\nu)$ is attainable, i.e.,
	\begin{equation}
		t_2^{\mathrm g}(\Theta)
		=\max_{r\leq\nu\leq1}T_\Theta(\nu).
		\label{eq:app-generalized-max}
	\end{equation}
	We evaluate the maximum in the right-hand side.
	Let
	\[
	D_\Theta(\nu)\coloneqq 
	2\left(
	1-\cos\frac{\Theta}{2}
	+\cos\frac{\Theta}{2}\nu^2
	-\sin\frac{\Theta}{2}\nu
	\right)
	\]
	be the denominator of $T_\Theta(\nu)$ (note that $D_\Theta(\nu)>0$).
	The derivative of $T_\Theta(\nu)$ is
	\[
	T_\Theta'(\nu)=\frac{H_\Theta(\nu)}{D_\Theta(\nu)^2},
	\]
	where
	\[
	\begin{aligned}
		H_\Theta(\nu)
		\coloneqq (2\nu-4\nu^3)D_\Theta(\nu)-2\nu^2(1-\nu^2)
		\left(2\cos\frac{\Theta}{2}\nu-\sin\frac{\Theta}{2}\right).
	\end{aligned}
	\]
	Since $\nu^2\geq r^2=\frac{3-\sqrt5}{2}>\frac{1}{6}$, we have
	\[
	H_\Theta'(\nu)
	=(2-12\nu^2)D_\Theta(\nu)
	-4\cos\frac{\Theta}{2}\nu^2(1-\nu^2)<0.
	\]
	Moreover, $H_\Theta(1)=-4(1-\sin\frac{\Theta}{2})<0$.
	Hence the maximum is attained at $\nu=r$ if $H_\Theta(r)\leq0$, and otherwise at the unique zero of $H_\Theta$ in the interval $(r,1)$.
	Now,
	\[
	H_\Theta(r)
	=2r^3\left[
	2r-2\cos\frac{\Theta}{2}
	+(2r-1)\sin\frac{\Theta}{2}
	\right]
	\]
	is strictly increasing in $\Theta$ and vanishes at
	\[
	\Theta_0^{\mathrm g}
	=4\arctan\left(
	\frac{2-\sqrt5+\sqrt{7-2\sqrt5}}{1+\sqrt5}
	\right)
	\simeq90.81^\circ.
	\]
	For $\Theta>\Theta_0^{\mathrm g}$, denote the unique zero of $H_\Theta$ in $(r,1)$ by $\nu_\Theta$, which equivalently satisfies
	\begin{equation*}
		\begin{aligned}
			2\cos\frac{\Theta}{2}\nu_\Theta^4
			-3\sin\frac{\Theta}{2}\nu_\Theta^3
			+4\left(1-\cos\frac{\Theta}{2}\right)\nu_\Theta^2+\sin\frac{\Theta}{2}\nu_\Theta
			-2\left(1-\cos\frac{\Theta}{2}\right)=0.
		\end{aligned}
	\end{equation*}
	Consequently,
	\begin{equation*}
		t_2^{\mathrm g}(\Theta)
		=\begin{cases}
			\displaystyle
			\frac{\sqrt5-2}{
				2-(\sqrt5-1)
				\left(\cos\frac{\Theta}{2}+\sin\frac{\Theta}{2}\right)},
			&\displaystyle
			\frac\pi2\leq\Theta\leq\Theta_0^{\mathrm g},\\[3mm]
			T_\Theta(\nu_\Theta),
			&\displaystyle
			\Theta_0^{\mathrm g}<\Theta<\pi.
		\end{cases}
	\end{equation*}
	We finally determine the minimum over $\Theta$.
	The choice 
	$(\xi,\eta)=(-\cos\frac{\Theta}{2},-\sin\frac{\Theta}{2})$ of generalized noise
	is admissible and yields the depolarized PVM pair with coefficient $2t-1$.
	Thus, by Theorem~\ref{thm:exact-RoISR-theta},
	\[
	t_2^{\mathrm g}(\Theta)
	\geq\frac{1+t^*_2(\Theta)}{2}
	\geq\frac{2+\sqrt3}{4}.
	\]
	At $\Theta=2\arccos(\frac{1}{\sqrt3})$, we have
	\[
	T_\Theta(\nu)
	=
	\frac{\nu^2(1-\nu^2)}
	{2-\sqrt3+\frac{2}{\sqrt3}(\nu-\frac1{\sqrt2})^2}
	\leq\frac{2+\sqrt3}{4},
	\]
	where the equality holds at $\nu=\frac{1}{\sqrt2}$.
	Hence, by Eq.~\eqref{eq:app-generalized-max},
	the lower bound is attained, and
	\begin{equation*}
		\min_{\Theta\in[\pi/2,\pi)}
		t_2^{\mathrm g}(\Theta)
		=\frac{2+\sqrt3}{4}
		\quad\text{at}\quad
		\Theta=2\arccos\frac1{\sqrt3}.
	\end{equation*}
	
	%--------------------------------------------------
	\subsection{Jointly measurable noise}
	For jointly measurable noise, Eq.~\eqref{ineq:Busch} applied to Eq.~\eqref{eq:app-reduced-noise} gives
	\[
	|\xi|+|\eta|\leq1.
	\]
	For $t<1$, this is equivalent, by Eq.~\eqref{eq:app-mu-nu}, to
	\begin{equation}
		\left|\mu-t\cos\frac{\Theta}{2}\right|
		+\left|\nu-t\sin\frac{\Theta}{2}\right|
		\leq1-t.
		\label{eq:app-jm-condition}
	\end{equation}
	As in the generalized-noise case, taking absolute values of $\mu$ and $\nu$ preserves line compatibility and cannot increase the left-hand side of Eq.~\eqref{eq:app-jm-condition} so that we can assume $\mu, \nu\geq0$.
	The threshold can thus be expressed as
	\begin{equation}
		t_2^{\mathrm{jm}}(\Theta)
		=
		\sup\left\{
		t\in[0,1]
		\ \middle|\
		\begin{aligned}
			&\exists\,\mu,\nu\geq0
			\text{ such that}\\
			&\mu+\nu^2\leq1,\quad
			\nu+\mu^2\leq1,\\
			&\left|\mu-t\cos\frac{\Theta}{2}\right|
			+\left|\nu-t\sin\frac{\Theta}{2}\right|
			\leq1-t
		\end{aligned}
		\right\}.
		\label{eq:app-jm-optimization}
	\end{equation}
	
	We first derive an upper bound from the two compatibility inequalities in Eq.~\eqref{eq:app-jm-optimization}.
	They imply
	\[
	2\geq\mu+\nu+\mu^2+\nu^2
	\geq\mu+\nu+\frac{(\mu+\nu)^2}{2},
	\]
	and hence $\mu+\nu\leq\sqrt5-1=2r$, with the equality only at $\mu=\nu=r$.
	On the other hand, Eq.~\eqref{eq:app-jm-condition} gives
	\[
	\mu+\nu
	\geq t\left(1+\cos\frac{\Theta}{2}+\sin\frac{\Theta}{2}\right)-1.
	\]
	Combining these inequalities, we obtain
	\begin{equation}
		t\leq
		\frac{\sqrt5}{1+\cos\frac{\Theta}{2}+\sin\frac{\Theta}{2}}.
		\label{eq:app2}
	\end{equation}
	To attain the equality, we must have $\mu=\nu=r$.
	At the stated value of $t$, we have
	\[
	t\left(\cos\frac{\Theta}{2}+\sin\frac{\Theta}{2}\right)-2r=1-t.
	\]
	Hence Eq.~\eqref{eq:app-jm-condition} holds if and only if $r\leq t\cos\frac{\Theta}{2}$, which is equivalent to
	\[
	\Theta\leq\Theta_0^{\mathrm{jm}},\quad
	\Theta_0^{\mathrm{jm}}\coloneqq 2\arccos\frac23.
	\]
	That is, the bound in Eq.~\eqref{eq:app2} is attained for $\frac{\pi}{2}\leq\Theta\leq\Theta_0^{\mathrm{jm}}$.
	For $\Theta>\Theta_0^{\mathrm{jm}}$, the preceding bound cannot be attained, since $\mu=\nu=r$ does not satisfy the noise constraint in Eq.~\eqref{eq:app-jm-condition} when the equality holds in Eq.~\eqref{eq:app2}.
	To derive a tight bound in this case, we use the following estimate for $\mu+\nu^2\leq1$.
	For any auxiliary parameter $\nu_0\geq\frac{1}{2}$, we have
	\[
	\mu+2\nu_0\nu
	\leq1-\nu^2+2\nu_0\nu
	\leq1+\nu_0^2.
	\]
	Moreover, Eq.~\eqref{eq:app-jm-condition} implies
	\[
	\left(\mu-t\cos\frac{\Theta}{2}\right)
	+2\nu_0\left(\nu-t\sin\frac{\Theta}{2}\right)
	\geq-2\nu_0(1-t).
	\]
	Combining these inequalities, we obtain
	\[
	t\le
	\frac{(1+\nu_0)^2}
	{\cos\frac{\Theta}{2}+2\nu_0(1+\sin\frac{\Theta}{2})}
	=:U_\Theta(\nu_0).
	\]
	For $\Theta>\Theta_0^{\mathrm{jm}}$, the bound $U_\Theta(\nu_0)$ is minimized at
	\[
	\nu_0=1-\frac{\cos\frac{\Theta}{2}}{1+\sin\frac{\Theta}{2}}
	\in(r,1),
	\]
	yielding
	\[
	t\leq
	\frac{2(1+\sin\frac{\Theta}{2})-\cos\frac{\Theta}{2}}
	{(1+\sin\frac{\Theta}{2})^2}.
	\]

	To show that this bound is tight, take $t$ equal to the right-hand side and set
	\[
	\mu=t\cos\frac{\Theta}{2},
	\quad
	\nu=t\left(1+\sin\frac{\Theta}{2}\right)-1.
	\]
	A direct substitution shows that these parameters satisfy all the constraints in Eq.~\eqref{eq:app-jm-optimization}, proving that the bound is attained.
	Consequently,
	\begin{equation}
		t_2^{\mathrm{jm}}(\Theta)
		=\begin{cases}
			\displaystyle
			\frac{\sqrt5}{1+\cos\frac{\Theta}{2}+\sin\frac{\Theta}{2}},
			&\displaystyle
			\frac\pi2\leq\Theta\leq\Theta_0^{\mathrm{jm}},\\[3mm]
			\displaystyle
			\frac{2(1+\sin\frac{\Theta}{2})-\cos\frac{\Theta}{2}}
			{(1+\sin\frac{\Theta}{2})^2},
			&\displaystyle
			\Theta_0^{\mathrm{jm}}<\Theta<\pi.
		\end{cases}
		\label{eq:app-jm-result}
	\end{equation}
	Finally, a straightforward calculation shows that the first branch of Eq.~\eqref{eq:app-jm-result} is minimized at $\Theta=\frac{\pi}{2}$, with value $\sqrt{10}-\sqrt5$, while the second is minimized at $\Theta=2\arccos(\frac{3}{5})$, with the smaller value $\frac{25}{27}$.
	Therefore,
	\begin{equation*}
		\min_{\Theta\in[\pi/2,\pi)}
		t_2^{\mathrm{jm}}(\Theta)
		=\frac{25}{27}
		\simeq0.92593
		\quad\text{at}\quad
		\Theta=2\arccos\frac35
		\simeq106.26^\circ.
	\end{equation*}

\end{document}